\documentclass[12pt]{article}
\usepackage{amsmath,amsthm,amssymb,euscript,epsf,epsfig,color,bbm}
\usepackage{array,comment}
\usepackage{fancybox}
\usepackage{hyperref} 
\usepackage{graphicx,ytableau}
\usepackage{cite}
\usepackage{hyperref}
\usepackage{xcolor}
\usepackage{young} 
\usepackage{tikz,pgfplots}
\usepackage{adjustbox}
\usepackage[most]{tcolorbox}
\usetikzlibrary{angles,quotes,arrows.meta,chains,matrix,scopes,calc,intersections,positioning,shapes.misc,decorations.markings,shapes.geometric}
\tikzset{cross/.style={cross out, draw=black,thick, minimum size=3*(#1-\pgflinewidth), inner sep=0pt, outer sep=0pt},
cross/.default={3pt}}

\newcommand{\be}{\begin{equation}}
\newcommand{\ee}{\end{equation}}
\newcommand{\bea}{\begin{eqnarray}\displaystyle}
\newcommand{\eea}{\end{eqnarray}}
\newcommand{\nnm}{\nonumber}

\makeatletter
\@addtoreset{equation}{section}
\makeatother

\def\one{{\hbox{ 1\kern-.8mm l}}}
\def\zero{{\hbox{ 0\kern-1.5mm 0}}}

\def\cA{{\cal A}}  \def\cC{{\cal C}}

  \def\cL{{\cal L}}
 \def\cN{{\cal N}} 
  \def\cR{{\cal R}}
 \def\cT{{\cal T}} 
  
 \def\cZ{{\cal Z}}

\newtheorem{conjecture}{Conjecture}
\newtheorem{theorem}{Theorem} 
\newtheorem{proposition}{Proposition} 
 
\newtheorem{corollary}{Corollary}

\begin{document}

\begin{center} 
{\LARGE \bf   Branching number, cycle types, and the large $n$ limit of conjugacy class sum products.  
\\
 }

 \medskip

\bigskip

{\bf Garreth Kemp}$^{a,*}$

\bigskip

$^a${\em Department of Physics,}\\
{ \em University of Johannesburg, } \\
{\em  Auckland Park, 2006, South Africa.  }\\
\medskip
E-mails:  $^{*}$garry@kemp.za.org,

\end{center}

\begin{abstract} 


Motivated by the recent construction of a monomial basis for the centre of the symmetric group algebra $\mathbb{C}\left[S_n\right]$ in terms of a distinguished set of conjugacy class sums, and its relevance to the $\frac{1}{2}$-BPS sector of $\mathcal{N}=4$ super Yang–Mills theory, we investigate the large $n$ behaviour of products of conjugacy class sums. We establish a close connection between the polynomial degrees of the corresponding Farahat-Higman structure constants and the branching numbers of the resulting cycle types. By organising the product into sectors of fixed branching number, we establish how the degrees of the structure constants are constrained by the reduction in branching number. For products involving a single cycle and an arbitrary cycle type, we determine the leading power of $n$ purely from the combinatorics of the input cycle types and prove that every cycle type whose corresponding structure constant has maximal degree in $n$ belongs to the minimal branching number sector. Using inequalities derived from the Riemann-Hurwitz formula, we obtain upper bounds on the degrees of the structure constants in the remaining branching number sectors. These inequalities constrain the possible cycle types that may appear. For the special case of $C_{(p)}^2$, we obtain a complete classification of the contributing cycle types and the degrees of their corresponding structure constants. We further derive a genus expansion for the structure constants and show that their leading large-$n$ contributions are determined entirely by genus-zero configurations. These results provide a first step towards understanding the large $n$ behaviour of monomial bases and may have further applications to $\frac{1}{2}$-BPS physics and large $N$ expansions of symmetric orbifold conformal field theories.

\end{abstract} 

\newpage

\tableofcontents

\section{Introduction}

The symmetric group, and its group algebra $\mathbb{C}(S_n)$, play a central role in the study of gauge-invariant operators in the $\frac{1}{2}-$BPS sector of $\cN = 4$ super Yang Mills theory. In the single-matrix sector, gauge-invariant operators can be expressed as linear combinations of multi-trace operators constructed from $n$ copies of a complex matrix $Z$, with each multi-trace labelled by a permutation in $S_n$. A convenient basis of operators is given by the trace of projectors acting on $n$ copies of $Z$, where the projector is an element of the centre of the symmetric group algebra, $\mathcal{Z}(\mathbb{C}[S_n])$. Each such projector is labelled by an irreducible representation $R$ of $S_n$ and the set of projectors form a basis for the centre. The centre has another basis consisting of the set of conjugacy class sums $\{ C_{\rho} \}$, where $\rho$ is a partition satisying $|\rho| \leq n$ and containing no parts equal to 1. Each such element $C_{\rho}$ consists of a sum of all permutations in the conjugacy class labelled by $\rho$, with the remaining $n - |\rho|$ points fixed.

The work of \cite{KempRamgoolam2019} identified a distinguished set of conjugacy class basis elements, $$\{ C_{(2)} , \cdots , C_{(k_*(n))} \},$$ which serves as a minimal generating set for $\cZ\left[ \mathbb{C}(S_n) \right]$. In \cite{KempRamgoolam2026}, the authors studied finite dimensional commutative associative semi-simple (CASS) algebras, of which  $\cZ\left[ \mathbb{C}(S_n) \right]$ is an example. Given a CASS algebra $\mathcal{A}_L$ with a minimal generating set $\{\mathcal{C}_1,\mathcal{C}_2,\ldots,\mathcal{C}_L\}$, a distinguished set of monomials of the form
\begin{equation}
\label{eq:Monomvec}
    \mathcal{C}^{\vec{m}}
    =
    \prod_{i=1}^{L}\mathcal{C}_i^{m_i}
\end{equation}
was conjectured to form a basis for $\mathcal{A}_L$. The particular monomials comprising this basis were determined from the combinatorics of a degeneracy graph defined in \cite{KempRamgoolam2026}. The total number of such monomials were proved to equal the dimension of $\cA_L$. Next, the general form of the change-of-basis matrix for the projector basis and the monomials was studied in  \cite{RamStud} and shown to always be invertible, thus establishing that the monomials in \cite{KempRamgoolam2026} do indeed form a basis for a CASS algebra. 

Returning to $\cZ\left[ \mathbb{C}(S_n) \right]$, any monomial of the $C_{(i)}$'s may be expanded in the conjugacy class basis
\begin{equation}
\label{eq:givenmonomial}
    \prod_{i=2}^{k^*(n)} C_{(i)}^{m_i}
    =
    \sum_{\substack{|\rho|\leq n\\m_1(\rho)=0}}
    a_\rho(n)C_\rho.
\end{equation}
where the coefficients $a_{\rho}(n)$ are comprised of the structure constants of the Farahat-Higman (FH) algebra  \cite{FH1959} evaluated at a particular $n$. For $\cR$ being the ring of integer-valued polynomials, the FH algebra is defined to be the free $\cR$-module with basis $C_{\rho}$ \cite{Ryba2021} equipped with the following product,
\bea
	C_{\sigma}\cdot C_{\tau} = \sum_{\rho} q^{\rho}_{\sigma,\tau}(t) C_{\rho}
\eea
where the structure constants $q^{\rho}_{\sigma,\tau}(t) $ are viewed as elements of $\cR$. 

The questions motivating the present paper are:
\emph{What is the asymptotic behaviour of the coefficients
$a_\rho(n)$, and hence of the monomials in the generating
elements, in the large-$n$ limit? Can a simpler description
of the monomial bases be obtained at leading order in $n$?}

As a first step towards addressing these questions, we
study the products of conjugacy class sums $C_\sigma \cdot C_\tau$,
with particular focus on the case where $\sigma = (p)$. Throughout this paper, we consider fixed
input cycle types and take $n>|\sigma|+|\tau|$. Our aim is to understand how the polynomial degrees of the corresponding FH structure constants are related to the cycle types appearing in the product.

Our key tool is the Ivanov-Kerov product formula (\ref{eq:FinalProductonCs1}) and (\ref{eq:FinalProductonCscoeff1}) which makes the $n$ dependence of the structure constants explicit. In particular, the degree of a structure constant $q^\rho_{\sigma,\tau}(n)$ is determined by the maximum number of fixed points that can be generated when permutations of cycle types $\sigma$ and $\tau$ multiply to give a permutation with non-trivial cycle type $\rho$. Here, generated fixed points refer to points belonging to the union of the non-trivial supports of the two input permutations, but which are fixed under their product.

We find that the number of fixed points generated, and therefore the degree of structure constants, for cycle types $\rho$ appearing in the product $C_\sigma \cdot C_\tau$ is directly controlled by the branching number $B(\rho)$ of the cycle types. The branching number admits several interpretations. It is the minimum number of transpositions required to realise a permutation of a given cycle type. It measures the total ramification at a branch point of a covering of Riemann surfaces \cite{HurwitzRamDMK}. $B$ is also known as the R-charge of twisted sector states in the symmetric orbifold conformal field theories \cite{AshokTroost2023}. Each cycle type that appears in $C_\sigma \cdot C_\tau$ can be classified according to its branching number. The highest branching number in the product is $B(\sigma) + B(\tau) $ and then decreases in steps of 2: 
\bea \label{eq:MaXBsigtau}B(\sigma) + B(\tau) - 2m . \eea
The product $C_{\sigma}\cdot C_{\tau}$ can be decomposed into sectors of fixed branching number labelled by the integer $m = 0, 1,2, \cdots , m_{max}$. I.e., every $\rho$ in a given sector has the same branching number given by (\ref{eq:MaXBsigtau}). The integer $m$ measures half the reduction in branching number relative to the maximal branching-number sector. It is known from the FH theory that the structure constants in the branching-number-preserving sector, corresponding to $m=0$, are independent of $n$. Non-trivial powers of $n$ can thus only arise in sectors of reduced branching number. It is natural to ask whether the degree of a structure constant is controlled more generally by the amount by which the branching number has reduced. 

\begin{figure}[ht!]
\centering

\begin{adjustbox}{max width=\textwidth}
\begin{tikzpicture}[
    x=1cm,
    y=1cm,
    font=\footnotesize,
    arrow/.style={
        -{Stealth[length=1.8mm]},
        line width=0.7pt
    },
    question/.style={
        align=center,
        inner sep=1pt
    },
    result/.style={
        align=center,
        text width=3.9cm,
        inner sep=2pt,
        font=\scriptsize
    },
    answer/.style={
        font=\scriptsize,
        inner sep=1pt,
        fill=white
    }
]

\node (start) at (0,0)
{$C_{(p)}C_{\tau}$};

\node[question] (size) at (0,-1.25)
{$|\tau|>p$?};

\draw[arrow] (start.south) -- (size.north);

\node[question] (containsP) at (-5.9,-3.10)
{Does $\tau$ contain\\a part equal to $p$?};

\node[question] (equalSize) at (5.9,-3.10)
{$|\tau|=p$?};

\draw[arrow]
(size.south west)
--
node[answer, above, sloped] {Yes}
(containsP.north east);

\draw[arrow]
(size.south east)
--
node[answer, above, sloped] {No}
(equalSize.north west);

\node[result] (equalP) at (-8.8,-5.65)
{$\tau_i=p$ for some $i$\\[1.5mm]
$d_{\max}=p$\\
$B(\rho)=B(\tau)-(p-1)$};

\node[question] (containsGreater) at (-3.2,-5.65)
{Does $\tau$ contain\\a part larger than $p$?};

\draw[arrow]
(containsP.south west)
--
node[answer, above, sloped] {Yes}
(equalP.north);

\draw[arrow]
(containsP.south east)
--
node[answer, above, sloped] {No}
(containsGreater.north); 

\node[result] (greaterP) at (-6.1,-8.55)
{$\tau_i>p$ for some $i$\\[1.5mm]
$d_{\max}=p-1$\\
$B(\rho)=B(\tau)-(p-1)$};

\node[result] (allSmaller) at (-1.4,-8.55)
{$\tau_i<p\ \text{for all }i$\\[1.5mm]
$d_{\max}=p-L$\\
$B(\rho)=B(\tau)-(p-1)+2(L-1)$};

\draw[arrow]
(containsGreater.south west)
--
node[answer, above, sloped] {Yes}
(greaterP.north);

\draw[arrow]
(containsGreater.south east)
--
node[answer, above, sloped] {No}
(allSmaller.north); 

\node[question] (singleP) at (3.2,-5.65)
{$\tau=(p)$?};

\node[result] (lessThan) at (8.8,-5.65)
{$|\tau|<p$\\[1.5mm]
$d_{\max}=B(\tau)$\\
$B(\rho)=(p-1)-B(\tau)$};

\draw[arrow]
(equalSize.south west)
--
node[answer, above, sloped] {Yes}
(singleP.north east);

\draw[arrow]
(equalSize.south east)
--
node[answer, above, sloped] {No}
(lessThan.north);

\node[result] (tauEqualsP) at (2.0,-8.55) 
{$\tau=(p)$\\[1.5mm]
$d_{\max}=p$\\
$B(\rho)=0$};

\node[result] (tauNotP) at (6.6,-8.55)
{$|\tau|=p,\ \tau\neq(p)$\\[1.5mm]
$d_{\max}=B(\tau)$\\
$B(\rho)=(p-1)-B(\tau)$};

\draw[arrow]
(singleP.south west)
--
node[answer, above, sloped] {Yes}
(tauEqualsP.north); 

\draw[arrow]
(singleP.south east)
--
node[answer, above, sloped] {No}
(tauNotP.north);

\end{tikzpicture}
\end{adjustbox}

\caption{Decision tree for the highest power of $n$ and the corresponding
branching number in the product $C_{(p)}C_{\tau}$.}
\label{fig:CpCtau-decision-tree}
\end{figure}
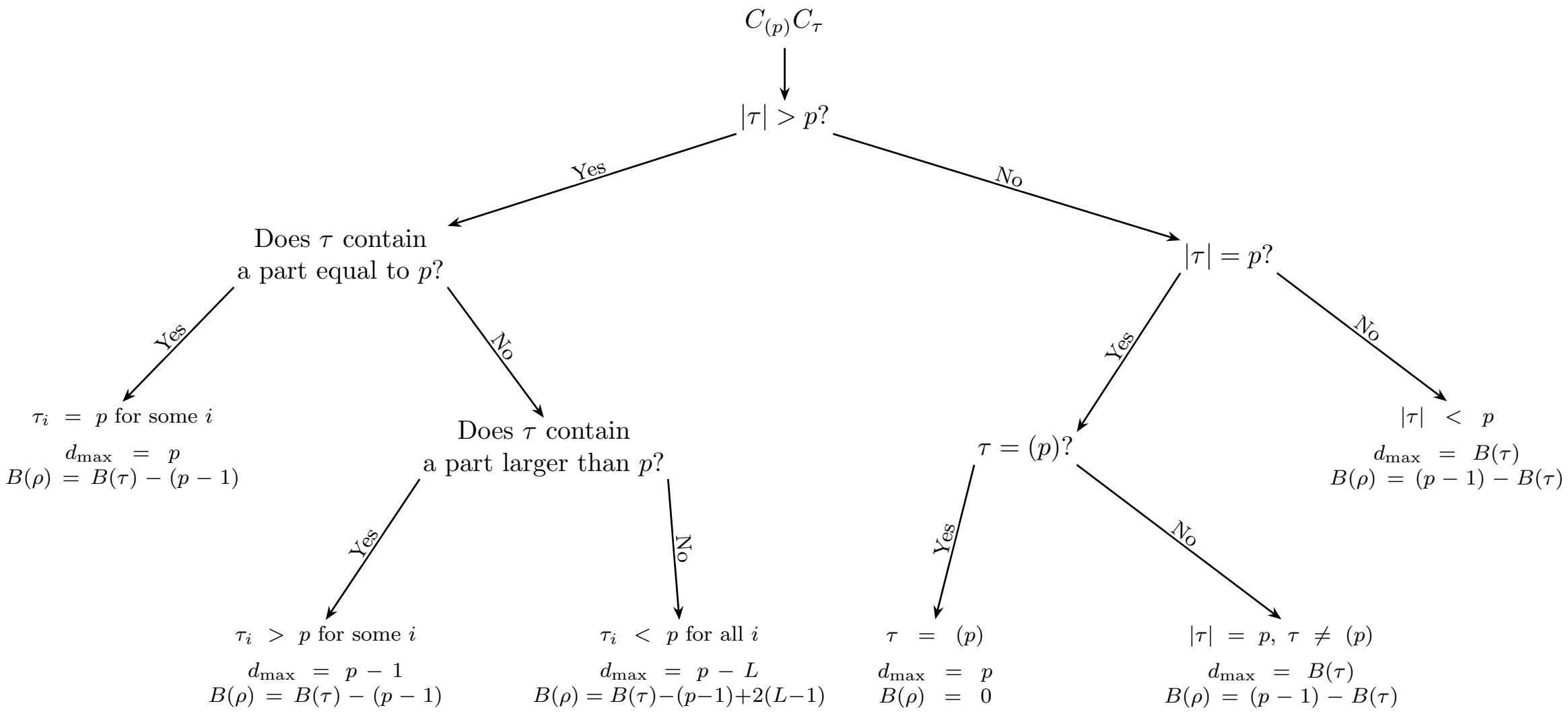

The main results of this paper are summarised as follows: 
 \begin{itemize}
   \item For $\sigma = (p)$ and arbitrary $\tau$, we determine the highest power in $n$ and its corresponding cycle type $\rho$ contributing to $C_{(p)}\cdot C_{\tau}$ based purely on $p$, and the combinatorics of $\tau$. The analysis naturally divides into three cases: $p < |\tau|$, $p= |\tau|$ and $p > |\tau|$. Our results are summarized in Figure \ref{fig:CpCtau-decision-tree}. 
    \item For the product $C_{\sigma} \cdot C_\tau$, we conjecture that every cycle type whose structure constant has the leading power of $n$ exists in the minimal branching-number sector that occurs in the product. We establish this for $C_{(p)}\cdot C_{\tau}$ in Theorem \ref{MaxnMinBranchingNum}.
   \item For the remaining cycle types contributing to $C_{(p)} \cdot C_{\tau}$, we show that the degrees of the corresponding structure constants are directly controlled by the integer $m$ in (\ref{eq:MaXBsigtau}). 
 \item We derive the following upper bound on the degree of a structure constant in a given sector $m$ in terms of $m , \ell(\rho) $ and $\ell(\tau)$:
  \begin{equation}
  \label{eq:constraintinintro}
  	d^{\rho,m}_{(p),\tau} \leq  m+\ell(\tau)  - \ell(\rho), \qquad m = 0,1,2, \cdots , m_{\mathrm{max}}.
  \end{equation}
  In sector $m = 0$ there is one exception which we discuss in section \ref{CpCtaudecomp}.
 \item Motivated by the computational results presented in Appendix \ref{lowdegcomputationsD1}, we establish a theorem that all cycle types $\rho$ in sector $m$ satisfying $\ell(\rho)\leq m+1$ are realized in $C_{(p)}^2$, with the degrees of their corresponding structure constants given by $d=m+1-\ell(\rho)$. For a fixed cycle type $\rho$, we demonstrate that the corresponding structure constant admits a genus expansion.
  \item For general $\tau$, although we do not completely determine all contributing cycle types, we use the above inequality to constrain the possible cycle types $\rho$, and their corresponding powers of $n$, according to its $\ell(\rho)$ in each branching-number sector.
\end{itemize}

These results may have interesting consequences for the work considered in \cite{RamSword}, where the authors studied two-point functions of gauge-invariant operators $O_{\sigma}$ constructed from conjugacy class sums, each labelled by a cycle type $\sigma$, in the presence of a witness field $A$. The single-matrix model considered in \cite{RamSword} is relevant to the $\frac{1}{2}$-BPS sector of $\cN = 4$ SYM theory. These two-point functions are shown to be linear combinations of the operators $O_{\rho}$ evaluated at $B=A^{-1}$, with the FH algebra structure constants appearing as the coefficients:
\begin{equation}
    \langle O_{\sigma}(Z)(O_{\tau}(Z))^\dagger\rangle_A
    = n!\sum_{\rho}q^{\rho}_{\sigma,\tau}(n)O_{\rho}(B).
\end{equation}
Our results concerning the polynomial degrees of these structure constants may be useful in studying the large $n$ behaviour of these correlation functions.
 
A further motivation for studying products of the form $C_{(p)}\cdot C_\tau$ is their relevance to the monomial bases introduced in \cite{KempRamgoolam2026}. For example, the expansion of powers of a generating element in the conjugacy class basis may be studied recursively through
\begin{equation}
    C_{(p)} \cdot C_{(p)}^{x-1}
    =
    \sum_\tau a_\tau(n)C_{(p)}\cdot C_\tau.
\end{equation}
The results of the present paper thus provide a first step towards a systematic understanding of the large-$n$ behaviour of monomials in the generating elements of $\mathcal{Z}(\mathbb{C}[S_n])$. 
 
Lastly, products of permutations, their resulting cycle structures and the associated combinatorial factors have also been studied extensively in the context of symmetric product orbifold CFTs, particularly in the computation of correlation functions of twist operators  \cite{LuninMathus,Pakmanetal}. In this setting, permutation products admit a geometric interpretation in terms of branched covering surfaces, with the Riemann–Hurwitz formula relating the cycle structures of permutations to the topology of the covering surface. The combinatorics associated with these coverings give rise to a genus expansion of the correlation functions, with the genus of the covering surface controlling the large-$N$ behaviour of the corresponding contributions. More recently, the works of \cite{AshokTroost2023,AshokTroost2024} investigated the algebraic structure of symmetric orbifold theories and the large-$N$ behaviour of their operator rings. In particular, the $R$-charge-preserving product considered in \cite{AshokTroost2023} corresponds to the branching number-preserving sector of the FH algebra. The results of the present paper complement these investigations by examining the relationship between the polynomial dependence on $n$ of the structure constants of $\mathcal{Z}\left[\mathbb{C}(S_n)\right]$, the branching numbers of the resulting cycle types and the genera of the orientable surfaces associated with the corresponding permutation factorisations.

The outline of the paper is as follows. In section \ref{FHproductformBdef}, we review the conjugacy class basis of $\cZ\left[ \mathbb{C}(S_n) \right]$, the Farahat-Higman algebra and the Ivanov--Kerov product formula. We define the branching number and review several known results relating branching number to the generation of fixed points in permutation products. This motivates the decomposition of conjugacy class
sum products into sectors of fixed branching number.

In section \ref{Leadingnsec}, we then study $C_{\sigma}\cdot C_{\tau}$. For a given single cycle $\sigma = (p)$ and given $\tau$, we determine the leading power of $n$ and its corresponding cycle type purely based on $p$ and on the structure of $\tau$. 
We demonstrate that every cycle type whose structure constant has the highest degree appears in the minimal branching number sector. 

In section \ref{BranNumDecomSec}, we investigate the degrees of the structure constants in the remaining branching-number sectors. Using inequalities derived from the Riemann-Hurwitz formula, together with a formula from \cite{FH1959} for the degree of a structure constant, we derive upper bounds on the degrees of the structure constants in terms of $m$, $\ell(\tau)$ and $\ell(\rho)$. For $C^{2}_{(p)}$, we present Theorem \ref{AllcycletypesarerealizedCpsq} and describe an algorithm for determining the contributing cycle types and their degrees. For a fixed non-trivial cycle type $\rho$ arising from overlapping supports we derive an expansion of the corresponding structure constant in terms of the genus of the orientable surface associated with the pair of permutations $(\alpha,\beta)$ whose product gives $\rho$. For general $C_{(p)}\cdot C_\tau$, we use the derived inequalities to constrain the possible cycle types contributing to each branching-number sector.


We then conclude with a discussion of our results as well as some future investigations. The appendices contain derivations of the Hurwitz equalities and inequalities used throughout the paper, proofs of various statements, and explicit computational examples illustrating our results.

\section{Farahat-Higman, branching number, and $n$ dependence}\label{FHproductformBdef}

\subsection{Conjugacy class basis for $\cZ\left( \mathbb{C}\left[S_n\right] \right)$}
The centre $\cZ\left( \mathbb{C}\left[S_n\right] \right)$ has a linear basis labelled by conjugacy classes of $S_n$. Let $C_{\rho}$ denote the sum of permutations belonging to the conjugacy class whose cycle type is $\rho \vdash |\rho| \leq n$. The partition $\rho$ has no parts equal to 1. For example, for $n=6$, the basis elements are
\bea
	\{ C_{\emptyset} , C_{(2)} , C_{(3)} , C_{(4)} , C_{(22)} , C_{(5)} , C_{(32)} , C_{(6)} , C_{(42)} , C_{(33)} , C_{(222)} \}.
\eea
We denote by $\ell(\rho)$ the number of non-zero parts in $\rho$, and $|\rho| = \sum^{\ell(\rho)}_{i=1}\rho_i$. In our conventions, $\ell(\emptyset) = 0$. The number of points that a permutation of cycle type $\rho$ acts non-trivially on is $|\rho|$. Let $d$ denote the non-trivial support of a permutation $\sigma$,
\[
d=\operatorname{supp}(\sigma)
=\{i\in\{1,\ldots,n\}\mid (i)\sigma \neq i\}.
\]
The restriction of $\sigma$ to $d$ is a bijection $d\to d$. For example,
in $S_6$ the class sum $C_{(3)}$ in cycle notation is
\bea
C_{(3)}
=
\sum_{1\leq i<j<k\leq 6}
\left[(i\,j\,k)+(i\,k\,j)\right].
\eea
For each term, the non-trivial support is
\[
d=\{i,j,k\}.
\]
Permutation $(123)$ has $d = \{1,2,3\}$, while permutation $(365)$ has $d = \{3,5,6\}$.

There is an alternative formulation as described in \cite{CGS}. For a general cycle-type $\rho \vdash n$, where 1's could be included, the reduced cycle type for $\rho$ is defined by $ \tilde\rho = (\rho_1 - 1 , \rho_2 - 1, \cdots )$. In this case, $\cC_{\tilde\rho}$ is the conjugacy class sum of permutations of $S_n$ with reduced cycle type $\tilde\rho$. The set $\{ \cC_{\tilde\rho} \}_{| \tilde\rho| + l(\tilde\rho) \leq n}$ forms a basis for $\cZ\left( \mathbb{C}\left[S_n\right] \right)$. For example, for $n=6$, the basis elements are
\bea
	\{ \cC_{(5)} , \cC_{(4)} , \cC_{(31)} , \cC_{(3)} , \cC_{(22)} , \cC_{(21)} , \cC_{(2)} , \cC_{(111)} , \cC_{(11)} , \cC_{(1)} , \cC_{\emptyset}  \}.
\eea

\subsection{The product formula}

We give the Farahat-Higman product formula for conjugacy class sums, written in terms of the structure constants of Ivanov and Kerov, \cite{IvanovKerov2003}. This formula makes the $n$-dependence completely explicit: all dependence on $n$ arises through binomial coefficients counting the possible numbers of generated fixed points, while the underlying structure constants remain independent of $n$. The formula for class sum products, derived in \cite{IvanovKerov2003}, is\footnote{In \cite{IvanovKerov2003}, they use the notation $C_{\sigma;n}$ where $\sigma$ is a partition of $r \leq n$ without any parts equal to 1.}
\bea
\label{eq:FinalProductonCs1}
	\boxed{C_{\sigma} \cdot C_{\tau} = \sum\limits_{ \substack{ | \rho | \leq n \\ m_{1}(\rho) = 0 } } q^{\rho}_{\sigma,\tau}(n) C_{\rho}}
\eea
where $m_i(\rho)$ is the number of parts of $\rho$ equal to $i$, and
\bea
\label{eq:FinalProductonCscoeff1}
				q^{\rho}_{\sigma,\tau}(n) = \sum\limits_{k\geq 0} f^{\rho \cup 1^k}_{\sigma,\tau}\binom{n-|\rho|}{k} .
\eea
The structure constants $f^{\rho \cup 1^k}_{\sigma,\tau}$ are \emph{independent of n}. The integer $k$ is the number of fixed points generated by multiplying a permutation $\alpha$, with cycle type $\sigma$, with $\beta$ having cycle type $\tau$, to give another permutation with cycle type $\rho$. As an example,
 \bea
 \label{eq:C3squared1}
 	C_{(3)}\cdot C_{(3)} &=& 5 C_{(5)} +2 C_{(33)} + 8C_{(22)} + \left[3\binom{n-3}{1} + 1\right] C_{3} + 2 \binom{n}{3}C_{\emptyset} 
\eea
The structure constants for $C_{(3)}$ are
\bea
	f^{(3)}_{(3) , (3)} = 1\qquad f^{(3)\cup 1}_{(3) , (3)} = 3
\eea
The cycle type $(3)$ appears because we could have permutations $\alpha = (123) , \beta = (123)$ to give $(123)\cdot (123) = (132)$ with no fixed point. Next, $(3)\cup 1$ appears because we could have permutations $\alpha = (132) , \beta = (234)$ to give $(132)\cdot (234) = (142)(3)$ with one fixed point being 3. In this paper, we denote the product of $\alpha$ and $\beta$ by $\alpha\beta$, or by $\gamma$.

\subsection{Degree $n$}

From the product formula (\ref{eq:FinalProductonCs1})  and (\ref{eq:FinalProductonCscoeff1}), the degree of $q^{\rho}_{\sigma,\tau}(n)$ as a polynomial in $n$ is
\be
\label{eq:maxk}
d^{\rho}_{\sigma,\tau} = \max\Big\{
k : 
f^{\rho\cup 1^k}_{\sigma,\tau}\neq 0
\Big\}.
\ee
Thus the leading large-$n$ contribution to the product $C_\sigma \cdot C_\tau$ comes from those cycle types $\rho$ maximizing $d^{\rho}_{\sigma,\tau}$. Farahat and Higman \cite{FH1959} have a formula determining the degree of the structure constant for a \emph{fixed} $\sigma,\tau$ and $\rho$. Let $d_1 = \hbox{supp}(\alpha)$, $d_2 = \hbox{supp}(\beta)$, and let the non-trivial cycle type of $\alpha\beta$ be $\rho$. Then, the formula is
\bea
\label{eq:FHformuladeg}
	d^{\rho}_{\sigma,\tau} =
\max_{\substack{
\alpha \sim \sigma,\;\beta \sim \tau\\
\operatorname{type}_{\mathrm{nt}}(\alpha\beta)=\rho
}}
\big(
|d_1\cup d_2|-|\rho|
\big)
\eea
For example, if $\alpha\beta = (1234)(56)(7)(8)$, then $\operatorname{type}_{\mathrm{nt}}(\alpha\beta) = (4,2)$. To understand formula (\ref{eq:FHformuladeg}), note that
\bea
	 |d_1 \cup d_2| &=& |\sigma| + |\tau| - |d_1 \cap d_2|\\
	 		&=& \hbox{total number of distinct points shifted by $\alpha$ and $\beta$.} 
\eea
Then, note that
\bea
	|\rho| = \hbox{total number of distinct points shifted by $\alpha\beta$.}
\eea
Thus, $ |d_1 \cup d_2| - |\rho|$ is the number of fixed points generated in the product of $\alpha$ and $\beta$. As we vary $\alpha$ and $\beta$, the supports $d_1$ and $d_2$ also could vary. Taking the max of $ |d_1 \cup d_2| - |\rho|$ gives the degree of the corresponding $q^{\rho}_{\sigma,\tau}(n)$. In our study, $\sigma$ and $\tau$ are fixed. We then determine the largest degree in $n$ as well as the corresponding $\rho$. In section \ref{BranNumDecomSec} we also study the remaining cycle types contributing to the product. The formula (\ref{eq:FHformuladeg}) will play a key role in our analysis.

\subsection{Branching number and the large $n$ expansion}\label{Branchingnumber}

\subsubsection{Definition}

Define the branching number of a cycle type
$\rho$ by
\be
\label{eq:Branchnumdef}
B(\rho)
=
|\rho|-\ell(\rho).
\ee
Equivalently, $B(\rho)$ is the size of the reduced cycle type for $\rho$: 
\[ B(\rho) = | \tilde\rho | = \sum_i (\rho_i-1) =
|\rho|-\ell(\rho). \]
Equivalently, $B(\rho)$ is the minimal number of transpositions required to realize a permutation of cycle type $\rho$. Indeed, a cycle of length $p$ may be written as a product of $p-1$
transpositions. For example, $\alpha = (123456) = (56)(45)(34)(23)(12)$. The branching numbers of some cycle types are
\be
B((6))=5,
\qquad
B((4,2))=3+1,
\qquad
B((3,3))=2+2,
\qquad
B(\emptyset)=0.
\ee
The decomposition of a permutation of cycle-type $\rho$ into $B(\rho)$ transpositions is not unique. Furthermore, adjoining fixed points does not change $B(\rho)$,
\be
B(\rho\cup 1^k)
=
(|\rho|+k)-(\ell(\rho)+k)
=
|\rho|-\ell(\rho)
=
B(\rho).
\ee
\emph{Thus, $B$ is insensitive to the number of fixed points generated in the product, while the degree in $n$ is determined precisely by the maximum number of fixed points that can occur.} Finally, for a fixed $|\rho|$, ($\rho \neq \emptyset$) the smallest possible value for $\ell(\rho)$ is $1$. This is when $\rho$ is a single cycle of length $|\rho|$. Thus,
\bea
	B(\rho) \leq |\rho| - 1.
\eea
Equality holds if and only if $\rho$ is a single cycle. The maximum possible branching number for a permutation that acts non-trivially on $p$ points is $p-1$ and achieved by a $(p)$-cycle.

\subsubsection{Observations }

We briefly mention several important consequences of the Farahat--Higman theory, including restrictions on the cycle types that can appear in products, the stability of branching-number preserving structure constants, and parity constraints. These observations are taken from \cite{CGS}.


For the product in (\ref{eq:FinalProductonCs1}):
\begin{enumerate}
  \item The structure constants $q^{\rho}_{\sigma , \tau} (n) \in \mathbb{Z}_{\geq 0} $, \label{qareintegers}
  \item $q^{\rho}_{\sigma , \tau} (n) = 0$ unless $ B(\rho) \leq B(\sigma) + B(\tau)$, \label{Bstaysordec}
  \item If $ B(\rho) = B(\sigma) + B(\tau) $, $q^{\rho}_{\sigma , \tau} (n) $ is a constant independent of $n$. Further, Proposition 2.1 in \cite{CGS} gives an upper bound on the degree of $q^{\rho}_{\sigma , \tau} (n)$: 
\bea
\label{eq:upperboundCGS}
	\frac{1}{2}\big[ B(\sigma) + B(\tau) - B(\rho)  \big] + \ell(\sigma) + \ell(\tau) - \ell(\rho)
\eea
However, the bound is not always tight. Indeed, for $\sigma = \tau = (p)$ and $\rho = \emptyset$, this evaluates to $p+1$. Comparing with example in (\ref{eq:C3squared1}) where $p=3$, the power of $n$ for $C_{\emptyset}$ is 3.
\item If $ B(\rho) = B(\sigma) + B(\tau)  $, then $\tilde{\sigma} \cup \tilde{\tau} \leq_R \tilde\rho$.
\item  Next, $B(\sigma) + B(\tau)$ and $B(\rho)$ have the same parity, i.e., $B(\sigma) + B(\tau)$ and $B(\rho)$ are both even or both odd.  \label{Bsameparity}
\end{enumerate}

\subsubsection{Branching number and power of $n$}

When considering the product $C_{\sigma} \cdot C_{\tau}$, the branching number of $\rho$ can either be preserved or lowered:
\bea
\label{eq:constraintonbranchingnumber}
	B(\rho) \leq B(\sigma) + B(\tau).
\eea
We now want to connect branching number to the number of fixed points $k$. The following implications hold \cite{FH1959}, \cite{AshokTroost2023}:

\medskip

\noindent
{\bf (i) Branching number preservation implies $k=0$.}\\
\noindent
{\bf (ii) $k>0$ implies branching number decreases.}\\

As a warm-up for our proofs in section \ref{Leadingnsec}, we review the proof the above statements. Part (i) is proved in \cite{FH1959}. Part (ii) is not directly stated in \cite{FH1959} but we now make this implication explicit.

\begin{proof}

Let permutation $\alpha$ have cycle-type $\sigma$, and let the set $d_1$ be the non-trivial support of $\alpha$. Similarly, let $\beta$ have cycle-type $\tau$ with non-trivial support $d_2$. \textbf{Assume that the branching number is preserved: $B(\rho) = B(\sigma) + B(\tau)$.}\\

Let $\alpha$ and $\beta$ be factorized into their minimal number of transpositions
\bea
	\alpha = \alpha_1 \cdots \alpha_{B(\sigma)}, \qquad \beta = \beta_1 \cdots \beta_{B(\tau)}. 
\eea
Then, the product $\alpha\beta = \alpha \cdot \beta$ is
\bea
\label{eq:alphabeta}
	\alpha\beta = \alpha_1 \cdots \alpha_{B(\sigma)}\beta_1 \cdots \beta_{B(\tau)}.
\eea
The permutation $\alpha\beta$ acts on the common set $d_1 \cup d_2$. In general, the RHS of (\ref{eq:alphabeta}) may not be minimal and the set $d_1 \cup d_2$ may contain fixed points. The cycle-type of $\alpha\beta$ is $\rho \cup 1^k$, where $\rho$ contains no 1's, and $k$ is the number of fixed points. However, since the branching number is preserved, we have $B(\alpha\beta) = B(\rho) = B(\sigma) + B(\tau)$, which is precisely the number of transpositions on the RHS of (\ref{eq:alphabeta}). Since the branching number of a permutation is the minimum number of transpositions needed to realize that permutation, the factorisation (\ref{eq:alphabeta}) of $\alpha\beta$ is minimal.\\

\textbf{Now assume that $\alpha\beta$ has a fixed point.} This means there exists an $i \in d_1 \cup d_2$ such that $(i) \alpha\beta = i$. Then we must have $i \in d_1$\footnote{\label{foot:1}Here, $i\in d_1\cup d_2$. If $i \notin d_1$ then it follows that $(i)\alpha = i$ and also $i \in d_2$. So, $(i)\alpha\beta = (i)\beta$. But since $d_2$ does not contain any fixed points under $\beta$, if $i\in d_2$ then $(i) \beta \neq i$. So if we want $(i) \alpha\beta = i$, we must have $i\in d_1$.}. Since $d_1$ does not contain any fixed points of $\alpha$, $(i)\alpha = j$. If permutation $\alpha$ sends $i$ to $j$, we can always choose a minimal transposition factorization of $\alpha$ such that $(ij)$ appears as one of the transpositions. Next, we must have $(j)\beta = i$, and we can write the factorization of $\beta$ such that $(ij)$ appears as one of the transpositions. Thus, $\alpha\beta$ takes the form
\bea
\label{eq:alphabetawithij}
	\alpha\beta = \alpha_1 \cdots (ij) \cdots \alpha_{B(\sigma)}\beta_1 \cdots (ij) \cdots \beta_{B(\tau)}.
\eea
Denote the string of transpositions sandwiched between the two $(ij)$'s in (\ref{eq:alphabetawithij}) by the single permutation $\xi_2$. Letting $\zeta = (ij) = \zeta^{-1}$, then
\bea
\label{eq:xi2conjtoxi1}
	\alpha\beta = \alpha_1 \cdots \zeta \xi_2 \zeta^{-1} \cdots \beta_{B(\tau)} = \alpha_1 \cdots \xi_1  \cdots \beta_{B(\tau)},
\eea
where $\xi_1$ is conjugate to $\xi_2$. Permutations $\xi_1$ and $\xi_2$ have identical cycle structure and therefore the same branching number. The net result is that the total number of transpositions in $\alpha\beta$ has been reduced by two. Thus, the RHS of (\ref{eq:alphabeta}) for $\alpha\beta$ is {\bf not} minimal and we have a contradiction. If we insist $B(\rho) = B(\sigma) + B(\tau)$ then the permutation $\alpha\beta$ cannot contain any fixed points. Thus, $k=0$ and from (\ref{eq:FinalProductonCscoeff1}), the corresponding structure constant is independent of $n$. 

From (\ref{eq:xi2conjtoxi1}), it also follows that
$$
	k>0 \hbox{ implies }  B(\rho) < B(\sigma) + B(\tau)  ,
$$
and the branching number is not preserved. 
\end{proof}
\emph{Every term in the product $C_{\sigma}\cdot C_{\tau}$ with non-trivial $n$-dependence lies strictly below the branching number preserving sector.}\\
\textbf{Comment:} The converse is false:
\be
k=0 \qquad \nRightarrow \qquad B(\rho)
=
B(\sigma) + B(\tau).
\ee
You can have terms in the product with no fixed points and smaller branching number. See (\ref{eq:C3squared1}) for example. In (\ref{eq:C3squared1}), we can have permutations $\alpha = (123)$, and $\beta = (124)$, with $d_1 \cup d_2 = \{ 1,2,3,4 \}$. The product gives $\rho = (2,2)$,
\bea
	 (123)\cdot (124) = (23)(12)\cdot (24)(12) = (14)(23), \nonumber
\eea
and the branching numbers (initial and final), are
\bea
	 		B\big((3)\big) + B\big((3)\big) &=& 4 , \qquad B\big((2,2)\big) = 2.\nonumber
\eea
Thus, for this configuration, $k=0$ \emph{and} $B(\rho) < B(\sigma) + B(\tau)$.	

\subsection{Decomposition by $B$ and powers of $n$}

Consider the product in (\ref{eq:FinalProductonCs1}) where the structure constants $q^\rho_{\sigma,\tau}(n)$ are polynomials in $n$. From observations \ref{Bstaysordec} and \ref{Bsameparity},
in general we can write
\bea
\label{BrhoeqBsigplusBtauminus2m}
B(\rho)
=
B(\sigma)+B(\tau)-2m,
\qquad
m=0,1,2,\ldots, m_{max}.
\eea
It is natural to organise the sum in (\ref{eq:FinalProductonCs1}) according to the branching number of the resulting conjugacy classes. Each $\rho$ falls into a particular sector labelled by $m$, 
\begin{equation}
C_\sigma \cdot C_\tau
=
\sum_{m\ge0}
\;
\sum_{\substack{\rho\\
B(\rho)=B(\sigma)+B(\tau)-2m}}
q^\rho_{\sigma,\tau}(n)\,
C_\rho.
\end{equation}
The sector $m=0$ consists of the terms for which the branching number is preserved, and the coefficients in this sector are independent of $n$, as follows from the Farahat-Higman theorem. Successive values of $m$ correspond to increasingly large reductions in branching number and are precisely the sectors in which powers of $n$ may appear.
\bea
\hbox{Integer $m$ measures the loss of branching number relative to the maximal sector.} \nonumber
\eea It is therefore natural to ask how $m$ constrains the number of generated fixed points, and hence the degree in $n$ of the corresponding structure constant. Equivalently, $m$ is precisely half of the total reduction in minimal transposition length when $\alpha$ multiplies $\beta$ to give cycle type $\rho$. One may be tempted to then infer that the maximum number of fixed points generated in sector $m$ is $m$. However, the relation is subtler than $k\le m$, as the simple example in (\ref{eq:C3squared1}) shows. Sections \ref{Leadingnsec} and \ref{BranNumDecomSec} determine this relation for products $C_{(p)} \cdot C_\tau$.


\begin{tcolorbox}
\begin{conjecture}\label{MaxnMinBranchingNum}
In the product $C_{\sigma}\cdot C_{\tau}$, every cycle
type whose corresponding structure constant has
maximal degree in $n$ belongs to the minimal
branching-number sector occurring in the product.
\end{conjecture}
\end{tcolorbox}
This suggests a close connection between the branching number filtration and the large $n$ filtration arising from generated fixed points. In section \ref{Leadingnsec}, we demonstrate that this conjecture is true for $C_{(p)}\cdot C_{\tau}$.

\subsection{A universal lower bound for $C_{\sigma}\cdot C_{\tau}$ }

In the product $C_{\sigma} \cdot C_{\tau}$, permutations $\alpha$ and $\beta$ will multiply to give permutation $\alpha\cdot \beta = \gamma$ of cycle type $\rho \cup 1^k$. This implies that 
\bea
\label{eq:alphaitogammabetainv}
	\alpha = \gamma \beta^{-1}.
\eea
From (\ref{eq:alphabeta}) and (\ref{eq:constraintonbranchingnumber}) we know that $B(\sigma) \leq B(\rho) + B(\tau)$, and it follows that
\bea
	 B(\sigma) - B(\tau) \leq B(\rho).
\eea
However, we can simultaneously consider
\bea
\label{eq:betaitogammaalphainv}
	\beta = \alpha^{-1} \gamma,
\eea
which then leads to $B(\tau) - B(\sigma) \leq B(\rho)$. Combining the two gives,
\bea
	\boxed{ \left| B(\tau) - B(\sigma) \right| \leq B(\rho).}
\eea
For $\sigma = (p)$, we get
\bea
\label{eqUnilowerbound}
	\left| B(\tau) - (p-1) \right| \leq B(\rho).
\eea
\textbf{Comment:} This lower bound is not always realised. In Appendix sections \ref{exampleC7C632} and \ref{exampleC7C53}, we compute $C_{(7)}\cdot C_{(6,3,2)}$ and $C_{(7)}\cdot C_{(5,3)}$. Their respective branching numbers and universal minima for the product are
\bea
	&&C_{(7)}\cdot C_{(6,3,2)}, \qquad B(\sigma) = 6, \qquad B((6,3,2)) = 8, \qquad \left| B(\tau) - (p-1) \right| = 2,  \nonumber\\
	&&C_{(7)}\cdot C_{(5,3)}, \qquad B(\sigma) = 6, \qquad B((5,3)) = 6, \qquad \left| B(\tau) - (p-1) \right| = 0. 
\eea
And yet, the minimum branching number for which the corresponding structure constant $q^{\rho}_{(p),\tau} $ is non-zero is
\bea
	&& C_{(7)}\cdot C_{(6,3,2)}, \qquad B_{min} = \min_{\substack{\rho : q^{\rho}_{(p),\tau} \neq 0}}B(\rho) = 4\\
	&& C_{(7)}\cdot C_{(5,3)}, \qquad B_{min} = \min_{\substack{\rho : q^{\rho}_{(p),\tau} \neq 0}}B(\rho) = 2.
\eea

\section{Highest power of $n$ and corresponding cycle type}\label{Leadingnsec}

Let $\alpha$ have cycle type $\sigma$, with non-trivial support $d_1$, where $|d_1| = |\sigma|$. Let $\beta$ have cycle type $\tau = (\tau_1 , \tau_2 , \cdots , \tau_{\ell(\tau)})$ and non-trivial support $d_2$, where $|d_2| = |\tau|$. Denote $\left[ \ell(\tau) \right] = \{ 1, \cdots , \ell(\tau) \}$. We may partition $d_2$ according to the parts of $\tau$:
\bea
	d_2 = \bigsqcup^{\ell(\tau)}_{i=1} d^{(i)}_{2} , \qquad \ell(\tau) \geq 1,
\eea
where $d^{(i)}_{2}$ is the non-trivial support of part $\tau_i$, and $ |d^{(i)}_{2}| = \tau_i.$ Example: $\tau = (4,3,3)$, we could have
\bea
	\beta_1 &=& (1,2,3,4)(5,6,7)(8,9,10) \qquad d_2 = \{ 1,2,3,4 \} \sqcup  \{ 5,6,7 \} \sqcup \{ 8,9,10 \},\\
	\beta_2 &=& (6,8,10,7)(1,2,4)(3,9,5) \qquad d_2 = \{ 6,8,7,10 \} \sqcup  \{ 1,2,4 \} \sqcup \{ 3,5,9 \}.
 \eea
Let $\cL$ be the set of labels for the subsets of $d_2$ (and therefore the parts of $\tau$) that have a non-empty intersection with $d_1$. Writing this definition out:
 \bea
 \label{eq:Ldef}
 	\cL &=& \{ I \in \left[ \ell(\tau) \right] \; ; \;  d_1 \cap d^{(I)}_{2} \neq \emptyset \} \qquad L = |\cL|, \\
	\hbox{Denote } \;\; \cT &=& \{ \tau_I \; ; \; I \in \cL \} .
\eea
\begin{proposition}\label{ificedpointelementofintersection}
Let $i \in d_1 \cup d_2 $ be a fixed point of $\alpha\beta$: $(i)\alpha \beta = i$. Then $i \in d_1 \cap d_2$.
\end{proposition}
\noindent
\begin{proof}
If $i \in d_1 \cup d_2 $ is a fixed point, we must have $i\in d_1$. See footnote \ref{foot:1} why this must be the case. Since $i \in d_1$, $(i)\alpha = j$, where $j\neq i$. Then
\bea
	(i)\alpha \beta = (j)\beta.
\eea 
Now $\beta$ must map $j$ back to $i$. Recall now that $\beta$ takes each point in $d_2$ to some other point in $d_2$ with no fixed points:
\bea
\label{eq:betamap1}
	\beta &:& d_2 \rightarrow d_2\\
\label{eq:betamap2}
	\beta &:& j \mapsto i, \qquad j\neq i.
\eea 
From (\ref{eq:betamap1}) and (\ref{eq:betamap2}), $j \in d_2$ and, importantly, $i\in d_2$. Thus, if $i\in d_1 \cup d_2$ is a fixed point of $\alpha\beta$, $i \in d_1 \cap d_2$. It also follows that the number of fixed points $k$ satisfies
 \bea
 \label{eq:Upperboundfork}
 	k \leq | d_1 \cap d_2 |.
\eea
\end{proof}
 
\begin{corollary}\label{Corollory1Disjointsupports}
If $ d_1 \cap d_2 = \emptyset$, then $ k = 0$. Furthermore, if $ d_1 \cap d_2 = \emptyset$ then $\alpha\beta$ has cycle type
\bea
\label{eq:unionptau}
	\rho = \sigma \cup \tau.
\eea
\end{corollary}
\noindent

\begin{proof}

That $k=0$ follows from (\ref{eq:Upperboundfork}). If $i\in d_1$, then $(i) \alpha = j \in d_1$. Since $d_1 \cap d_2 = \emptyset$, $i\notin d_2$, and it follows that $(i)\alpha \beta = (j) \beta = j \in d_1$. Thus, $\alpha \beta$ permutes $i$ according to the permutation $\alpha$ with cycle type $\sigma$. Alternatively, if $i \in d_2$, $i$ is not in $d_1$, and it follows that $(i)\alpha\beta = (i)\beta = j \in d_2$, and $\alpha \beta$ permutes $i$ according to the permutation $\beta$ with cycle type $\tau$. Thus, the cycles of permutation $\alpha$ must be disjoint from the cycles of $\beta$. 

\end{proof}
Note that, for  $ d_1 \cap d_2 = \emptyset$, equation (\ref{eq:unionptau}) implies that the branching number is preserved $B(\rho) = B(\sigma) + B(\tau)$, as well as $|\rho| = |\sigma| + |\tau|$.

\subsection{Case $p < |\tau| $}  \label{SecCasetaubigp}
 
Now we consider $\sigma = (p)$ with $|d_1| = p$. Our goal is to determine the maximum possible number of generated fixed points in the product $C_{(p)} \cdot C_{\tau}$. From Proposition \ref{ificedpointelementofintersection}, generated fixed points can only belong to $d_1 \cap d_2$ with $k \leq |d_1 \cap d_2|$. We restrict our attention to configurations which \emph{maximise} $|d_1 \cap d_2|$. Since $p < |\tau|$, which means that $|d_1| < |d_2|$, the maximum is obtained when
\bea
\label{eq:d1subsetofd2}
	d_1 \subset d_2.
\eea
It follows from (\ref{eq:d1subsetofd2}) and (\ref{eq:Upperboundfork}) that,
\bea
\label{eq:Globalmaxp}
	\hbox{Max} |d_1 \cap d_2| = p. 
\eea

\begin{proposition}\label{Proptauieqp}
If $\tau_i = p$ for some $i \in \{ 1 , \cdots , \ell(\tau)\}$, then the maximum number of fixed points is $p$. The branching number corresponding to this case of $p$ fixed points is $B(\tau) - (p-1)$.
\end{proposition}
\noindent
\begin{proof}
Since $\tau_i = p$, permutation $\beta$ contains a disjoint $p$-cycle in its cycle structure. The support of this $p$-cycle is $d^{(i)}_{2}$, with $|d^{(i)}_{2}| = p$. It will be useful to relabel the support of $\alpha$ 
\bea
\label{eq:supportforalphaitois2}
	d_1 = \{ i_1 , i_2 , \cdots , i_{p}  \}
\eea
and without loss of generality, we can consider
\bea
\label{eq:alphaitois2}
	\alpha = (i_1 , i_2 , i_3 , \cdots , i_p). 
\eea
Furthermore, we can always choose $d^{(i)}_{2} = d_1$, and the $p$-cycle corresponding to $\tau_i$ to be inverse to $\alpha$. Here $\cL = \{i\}$, $\cT = \{ \tau_i \}$ with $L = 1$. In this case, $\beta$ restricted to $d^{(i)}_{2}$ is
\bea
	(\beta) |_{d^{(i)}_{2}} = (i_1 , i_p , i_{p-1} , \cdots , i_3 , i_2  ). 
\eea
Thus, there always exists a $\beta$ of the form 
\bea
\label{eq:betaitoalphainvgamma}
	\beta = \alpha^{-1}\gamma,
\eea
where $\gamma$ is a permutation with cycle type $\tau \setminus \tau_i$. When these $\alpha$ and $\beta$ permutations multiply, all points in $d_1$ are fixed points, and the total number of fixed points is $p$. Furthermore, from (\ref{eq:Globalmaxp}) $p$ is the maximum number of fixed points possible in $C_{(p)}\cdot C_{\tau}$.

Next, the branching number of $\alpha$ is $B(\sigma) = p-1$. From (\ref{eq:betaitoalphainvgamma}), the branching number of $\beta$ is $B(\tau) = ( p - 1 ) + B( \gamma )$. Solving for $B( \gamma )$, we find the desired result. 
\end{proof}

\paragraph{Comments}
\begin{itemize}
  \item We have shown that a fixed point can only belong to $d_1 \cap d_2$ which lead to (\ref{eq:Upperboundfork}). We are considering the case where $p < |\tau|$, as well as a configuration that maximises $|d_1 \cap d_2|$: $d_1 \subset d_2$. Thus, the maximum is then given by (\ref{eq:Globalmaxp}), and Proposition \ref{Proptauieqp} gives a configuration for $\tau$ for which $k$ saturates this bound. This is also consistent with the results derived in Appendix \ref{Secondineq}.
  \item There could be other parts of $\tau$ also equal to $p$, and so there could be more than one $p$-cycle in $\tau$. However, $\alpha$ does not interact with any of these other $p$-cycles if their supports do not overlap. From Corollary \ref{Corollory1Disjointsupports}, if $d_1 \cap d^{(k)}_{2} = \emptyset$ then $ d^{(k)}_{2} $ does not contain any fixed points. For example, in $C_{(4)} \cdot C_{(5,4,4,3,2)}$, we would have a contribution from $C_{(5,4,3,2)}$ with 4 fixed points. 
\end{itemize}

\begin{proposition}\label{Proptauigeqp}
Let no part in $\tau$ equal $p$. If $\tau_i > p$ for some $i \in \{ 1 , \cdots , \ell(\tau)\}$, then the maximum number of fixed points is $p-1$. The branching number corresponding to this case of $p-1$ fixed points is $B(\tau) - (p-1)$.
\end{proposition}
\noindent
\begin{proof}
We again consider (\ref{eq:supportforalphaitois2}) and (\ref{eq:alphaitois2}) for $d_1$ and $\alpha$. We can choose the support of the $\tau_i$-cycle to be 
\bea
	d^{(i)}_2 = \{ i_1 , \cdots , i_p , i_{p+1} , \cdots , i_{\tau_i} \}. 
\eea
Such a configuration is sure to be realized in $C_{\tau}$. Again, $\cL = \{i\}$ with $L = 1$. Assume all points $i_1 , \cdots i_{p}$ are fixed points. This means
\bea
\label{eq:allpfixedpoints2}
	(i_x)\alpha\beta &=& (i_{x+1})\beta = i_x , \qquad x = 1,\cdots , p-1,\\
	 (i_{p})\alpha\beta &=& (i_1)\beta = i_p.\nnm
\eea
But this implies that $\tau_i$ in $\beta$ is a closed $p$-cycle $(i_1 , i_p , \cdots , i_3 , i_2)$, which is a contradiction. $\tau_i$ should be a single cycle acting on all the points in its support $d^{(i)}_{2}$, where $|d^{(i)}_{2}| > p$. 
Thus, not all points $i_1 , i_2 ,\cdots , i_p$ can be fixed and $k_{max} = p-1$.

If we assume points $i_1 , i_2 ,\cdots , i_{p-1}$ are fixed points, we would still have the first $p-1$ equations in (\ref{eq:allpfixedpoints2}), but we could then have a configuration for $\beta$ such that
\bea
	(i_p) \alpha\beta &=& (i_1)\beta = i_{p+1}\nonumber\\
	(i_{p+1}) \alpha\beta &=& (i_{p+1})\beta = i_{p+2}, \qquad \hbox{where we used } i_{p+1} \notin d_1 \nonumber\\ 
\label{eq:effectofalphabeta}
	&\vdots&\\
	(i_{\tau_i})\alpha\beta &=& (i_{\tau_i}) \beta = i_p,  \qquad \;\;\;\;\; \hbox{where we used } i_{\tau_i} \notin d_1 . \nonumber 
\eea
Above, the $(p)$-cycle $\alpha$ only interacts with the $\tau_i$-th cycle in $\tau$. It can be seen from (\ref{eq:effectofalphabeta}) that the result of $\alpha\beta$ restricted to $d^{(i)}_{2}$ is a single cycle of length $\tau_i - (p - 1)$\footnote{Since $\tau_i > p$, it follows $\tau_i - p + 1 > 1 $ so that this particular cycle can never be a trivial 1-cycle.}. It follows that the resulting cycle type is
\bea
\label{eq:cyclerhotaubigpnoparteqp}
	\rho = (\tau \setminus \tau_{i}) \cup (\tau_i - p + 1).
\eea
The cycle type $\rho$ has branching number,
\bea
	B(\rho) =  \sum_{j\neq i}(\tau_j-1)  + \tau_i - p = B(\tau) - (p-1).
\eea
\end{proof}
We can also use the Farahat-Higman formula (\ref{eq:FHformuladeg}) to show $|\rho| = \sum_{j\neq i}\tau_j + (\tau_i - p + 1)$. We present this in Appendix \ref{AltproofforPropProptauigeqp}. We now introduce a proposition needed for the next case we consider. First, define
\bea
	k_i \equiv \hbox{Number of fixed points belonging to $d_1 \cap d^{(i)}_2 $}.
\eea

\begin{proposition}\label{Propdd1intd2imaxnumfp}
Let $\emptyset \neq d_1 \cap d^{(i)}_2$. If $d_1 \cap d^{(i)}_2  \subsetneq d_1$ then 
\bea
	k_i \leq | d_1 \cap d^{(i)}_2| - 1.
\eea
\end{proposition}
\noindent
\begin{proof}
Let $S = d_1 \cap d^{(i)}_{2}$ with $|S| < p$. I.e., $S$ is a proper subset of $d_1$. Assume that all points in $S$ are fixed points under $\alpha\beta$. Consider some $a \in S$. Since $\alpha: d_1 \rightarrow d_1$, we have $(a)\alpha \in d_1$. Next, by assumption, $a$ is a fixed point: $(a)\alpha\beta = a$. It follows that $(a)\alpha = (a)\beta^{-1}$. If $\beta: d^{(i)}_{2} \rightarrow d^{(i)}_{2}$, then also $\beta^{-1}: d^{(i)}_{2} \rightarrow d^{(i)}_{2}$. Thus, $(a)\beta^{-1} \in d^{(i)}_{2}$, which implies that $(a)\alpha \in d^{(i)}_{2}$. This shows that $(a)\alpha \in S$ for any $a \in S$. Thus, $\alpha: S \rightarrow S$ and $S$ is an $\alpha$-invariant proper subset which is a contradiction. Permutation $\alpha$ is a closed $p$-cycle instead. Thus, not all points $a \in S$ can be fixed points, and consequently  
\bea
\label{eq:attainability1}
	k_i \leq |d_1 \cap d^{(i)}_{2}| - 1.
\eea
\end{proof}
\paragraph{This upper bound can be attained.} For example, if we consider
\bea
\label{eq:attainability2}
	\alpha = (i_1 , i_2 , \cdots , i_{|S|} , j_1 , \cdots j_{y}), \qquad j_{q} \notin S,
\eea
and the single cycle $(\tau_i)$ of $\beta$ acting on $d^{(i)}_{2}$ such that
\bea
\label{eq:attainability3}
	(i_2)\beta = i_1, \hspace{10pt} (i_3)\beta = i_2, \hspace{10pt} \cdots \hspace{10pt} (i_{|S|})\beta = i_{|S|-1}.
\eea
Then we have
\bea
\label{eq:attainability4}
	(i_{r}) \alpha\beta = i_r, \qquad \hbox{for } r = 1,2,3 , \cdots , |S| - 1. 
\eea
What about the extra $j_q$'s ? Note, $j_q \notin S$. But we also have $j_q \in d_1$, which means that $j_q \notin d_2^{(i)}$. Therefore the $\tau_i$-cycle of $\beta$ acts trivially on the $j_q$’s, and they do not contribute to any fixed points of $\alpha\beta$.

The support $d_1$ is fully distributed over $L$ subsets of $d_{2}$\footnote{This follows from recalling that $L = |\cL|$, as defined in (\ref{eq:Ldef}), which, for a specific configuration of $\alpha$ and $\beta$, is the number of $d_2$ subsets having non-empty intersection with $d_1$. Also, recall that $|\tau| > p$ and $d_1 \subset d_2$.}. In what follows, we take $L$ to be the \emph{minimum} number of $d_2$ subsets that $d_1$ is distributed over. A minimum is always achievable. For example, given $\alpha$ with support $d_1$, there will always be a $\beta$ with cycle type $\tau = (\tau_1 , \tau_2 , \cdots \tau_{\ell(\tau)})$ and support $d^{(1)}_{2}\sqcup d^{(2)}_{2} \cdots d^{\ell(\tau)}_{2}$ for which all of $d_1$ is distributed over the first $L$ subsets. Since $\tau_1 \geq \tau_2 \geq \cdots$, distributing $d_1$ over the first $L$ subsets ( the $L$ largest cycles of $\tau$ ) minimises the number of cycles required, as these cycles have the largest capacity to accommodate points of $d_1$. Any configuration using fewer than $L$ cycles is not possible.

\begin{proposition}\label{Proptauilp}
If $\tau_i < p$ for all $i \in \left[\ell(\tau) \right]$, then the maximum number of fixed points is $p-L$. The branching number corresponding to this case is $B(\tau) - (p-1) + 2(L-1)$.
\end{proposition}
\noindent
\begin{proof}
Since $\tau_i < p$ for all $i$, we must have $L \geq 2$\footnote{I.e., all of $d_1$ can never be contained inside a single subset of $d_2$, or equivalently a single part of $\tau$.}. Let 
\bea
\label{eq:d1distributedoverlsubsets2}
	| d_1 \cap d^{(I)}_{2} | &=& x_I, \qquad I \in \cL . \\
	\hbox{Necessarily, we must have } \sum_{I\in \cL} x_I &=& p.
\eea	
From Proposition \ref{Propdd1intd2imaxnumfp}, the maximum number of fixed points in any intersection whose cardinality is $x_I < p$ is $x_I - 1$. Thus, the total maximum number of fixed points is 
\bea
\label{eq:kmaxeqpminL}
	k_{max} &=& \sum_{I\in \cL} ( x_I - 1) = p-L.
\eea
To see that this upper bound is attainable, one can easily extend the arguments from equations (\ref{eq:attainability2}) to (\ref{eq:attainability4}). For such a configuration, when the single cycle $\alpha$ hits these corresponding $L$ cycles in $\beta$ of lengths $\tau_I, I \in \cL$, it is possible that we obtain:
\bea
\label{eq:singlecycleoflengthtauLminusPmL}
	\hbox{The $L$ cycles combine into a single cycle of length} = \sum_{I\in \cL} \tau_I - (p-L).
\eea
The proof of this statement is presented in Appendix \ref{Proofofsinglecyclestatement}. The cycle type $\rho$ for $C_{\rho}$ is
\bea
\label{eq:cycletyperhoLtauilesspalli}
  	\rho = \big( \tau \setminus \cT \big) \cup \Big( \sum_{ I \in \cL } \tau_{I} - (p-L) \Big) 
\eea
with branching number
\bea
	B(\rho) &=& \sum_{I \in \left[ \ell(\tau) \right] \setminus \cL} (\tau_I - 1) + \sum_{I \in \cL} \tau_I  - (p-L ) - 1  \nonumber \\
			&=& \sum_{I \in \left[ \ell(\tau) \right] \setminus \cL} (\tau_I - 1) + \sum_{I \in \cL} \tau_I  - (p-L ) - 1  + (L+1) - (L+1)  \nonumber \\
			&=& \sum_{I \in \left[ \ell(\tau) \right] \setminus \cL} (\tau_I - 1) + \sum_{I \in \cL} ( \tau_I - 1 ) - (p-1)  + 2L -2  \nonumber \\
\label{eq:BranchingnumberGeneral2}
	&=& B(\tau) -(p-1) + 2(L - 1).
\eea
\end{proof}
\paragraph{Branching number is a minimum.} Begin from equation (\ref{BrhoeqBsigplusBtauminus2m}). In Appendix \ref{Bminproof}, we use the Hurwitz inequality to establish $p-L \geq m$. Then,
\bea
B(\rho) &=& B(\sigma)+B(\tau)-2m \nnm \\
            &=&(p-1)+B(\tau)-2m,\\
       	&\geq& (p-1)+B(\tau)-2(p-L), \nnm
\eea
which simplifies to $B(\tau) -(p-1) + 2(L - 1)$.
\paragraph{Comments} 

\begin{itemize}
  \item To establish that this upper bound for $k$ holds also for configurations in which $d_1$ is not fully contained in $d_2$, we appeal to the inequalities derived in Appendix \ref{Bminproof}. Since $\tau_i<p$ for all $i$, $\rho$ has at least one non-trivial cycle and we can therefore apply equation (\ref{eq:kleqmA2app}): $k\leq m$. Furthermore, equation (\ref{eq:m-pr}) states that $m\leq p-r$, where $r$ denotes the number of cycles of $\beta$ intersecting $d_1$, including trivial 1-cycles. Since $r\geq L$, it follows that $k\leq m\leq p-r\leq p-L$. Thus, no configuration with a smaller intersection of the supports can generate more than $p-L$ fixed points.
  \item The cycle type given in (\ref{eq:cycletyperhoLtauilesspalli})  is one possible leading cycle type, but need not be unique. For example, in $C_{(7)}C_{(6,3,2)}$, we have $L=2$ and $k_{\max}=5$.
The leading cycle types are $(3,3)$, $(4,2)$ (depending on how $d_1$ is distributed over $d_2$) and $(3,2,2)$, as shown in Appendix \ref{CpCtauexamples}. The presence of $(3,2,2)$ illustrates that configurations in which $d_1$ is not fully contained in $d_2$ may also contribute at leading order in $n$.
\item Lastly, we have
\bea
\label{eq:mmaxtaugreaterp}
	m_{\max} = p - L < B(\tau), \qquad L \geq 1.
\eea
This can be seen, for example, by solving $p-1 + B(\tau) - 2m_{\max} = B(\tau) -(p-1) + 2(L - 1)$ for $m_{\max}$. When $L=1$, $m_{\max}$ is indeed equal to $p-1$. The inequality in (\ref{eq:mmaxtaugreaterp}) follows from the fact that $p < |\tau|$ and the definition of $L$ being the minimum number of cycles of $\tau$ required to accommodate all $p$ points of $d_1$. Thus, we can write
\bea
	B(\tau) = \sum^{L}_{i=1} \tau_i - L + \sum^{\ell(\tau)}_{i=L+1} (\tau_i - 1) = p-L + \sum^{\ell(\tau)}_{i=L+1} (\tau_i - 1) > p-L.
\eea
where we used $\sum^{L}_{i=1} \tau_i = p$. 
\end{itemize}

\subsection{Case $p = |\tau|$}  \label{sectaueqp}

If $|\tau| = p$, all cycle types $\tau$ will be partitions of $p$ with no parts equal to 1. We consider the configuration where $d_1 = d_2$, i.e., the supports for $\alpha$ and $\beta$ coincide. We can have the following two cases:
\begin{itemize}
  \item \bea
  	\tau_{1} = p, \qquad \tau = (p)
  \eea
  Here $\beta$ is a single cycle with length $p$. This case was considered in Proposition \ref{Proptauieqp} and the results apply here as well.
  \item \bea
  	\tau_i < p \qquad \hbox{for all } i \in \{ 1, \cdots , \ell(\tau) \}.
  \eea
  Since $|\tau| = p$, and we are considering $d_1 = d_2$, it must be the case that $d_1$ is distributed over all $\ell(\tau)$ parts of $d_2$. 
  We can form a partition for $d_1$ having exactly parts $\tau_1 , \cdots , \tau_{\ell(\tau)}$ and we place exactly $\tau_i$ elements of $d_1$ into subset $d^{(i)}_{2}$. Thus,
  \bea
  	\cL = \left[ \ell(\tau) \right], \qquad L = \ell(\tau),
  \eea
  and
  \bea
	| d_1 \cap d^{(I)}_{2} | &=& \tau_I, \qquad \forall \;\; I \in \cL =  \left[ \ell(\tau) \right].
\label{eq:d1distributedoverallsubsets}
\eea
Using Proposition \ref{Propdd1intd2imaxnumfp}, the maximum total number of fixed points possible is
\bea
\label{eq:maxnumfpfortaulessthanp}
	k_{max} = \sum^{\ell(\tau)}_{i=1}(\tau_i - 1) = p - \ell(\tau) = B(\tau).
\eea
Again, to see that this upper bound is attainable, one can apply the arguments from equations (\ref{eq:attainability2}) to (\ref{eq:attainability4}). To obtain the resulting cycle type, we can apply (\ref{eq:singlecycleoflengthtauLminusPmL}) (which again follows from Farahat-Higman formula). We find
\bea
\label{eq:ellrho1}
		\ell(\rho) &=& 1,\\
\label{eq:ellrho2}
		 \rho &=& (p - B(\tau))  ,\\
\label{eq:ellrho3}
		 B(\rho) &=& (p-1) - B(\tau) .
\eea
To see that the upper bound on the number of generated fixed points is global, for $\tau\neq(p)$ and $|\tau|\leq p$, equation (\ref{eq:kleqmA2app}) gives $k\leq m$. Furthermore, the universal lower bound (\ref{eqUnilowerbound}) implies $m\leq B(\tau)$. Thus, $k\leq m\leq B(\tau)$ for any configuration, and the configuration constructed above saturates this bound.
\end{itemize}

\subsection{Case: $p > |\tau|$}  

Here we still want to maximize $d_1 \cap d_2$. Since $|\tau| < p$, we now consider $d_2 \subset d_1$.  We can only have
\bea
  	\tau_i < p, \qquad \hbox{for all } i \in \left[\ell(\tau)\right] = \{ 1, \cdots , \ell(\tau) \}.
  \eea
All points contained in subsets $d^{(i)}_{2}$ are also points in $d_1$, and we once again have (\ref{eq:d1distributedoverallsubsets}) with maximum number of fixed points possible again given by $k_{\max} = B(\tau)$. Using (\ref{eq:singlecycleoflengthtauLminusPmL}), the result is again a permutation with cycle type given by (\ref{eq:ellrho2}). The branching number is again (\ref{eq:ellrho3}). 

The construction underlying (\ref{eq:singlecycleoflengthtauLminusPmL}), as presented in Appendix \ref{Proofofsinglecyclestatement}, also extends to this case by including the $p-|\tau|$ points belonging to $d_1\setminus d_2$ as trivial cycles of $\beta$.
The resulting permutation has a single non-trivial cycle of length $p-B(\tau)$.

\paragraph{Comment} For the cases $p = |\tau|$, and $p > |\tau|$,
\bea
\label{eq:mmaxtaulessp}
	m_{\max} = B(\tau) \leq p-1.
\eea
This is consistent for the case $\tau = (p)$, where $B(\tau) = p-1$. Combining all of the cases, from (\ref{eq:mmaxtaugreaterp}) and (\ref{eq:mmaxtaulessp}), we have
\bea
\label{eq:mmax}
	m_{\max} \leq \min(p-1 , B(\tau)).
\eea

\subsection{Theorem for $C_{(p)} \cdot C_\tau$ and summary of results}
\begin{tcolorbox}
\begin{theorem}\label{MaxnMinBranchingNum}
In the product $C_{(p)}\cdot C_{\tau}$, every cycle
type whose corresponding structure constant has
maximal degree in $n$ belongs to the minimal
branching-number sector occurring in the product.
\end{theorem}
\end{tcolorbox}
To justify this theorem, we present a summary of our results. 

\subsubsection*{Lower Bound for Branching number:}
In the product (\ref{eq:FinalProductonCs1}),
\bea
	\boxed{ \left| B(\tau) - (p-1) \right| \leq B(\rho).}
\eea
The analysis separates into three distinct cases.
\vspace{3mm}
\begin{table}[h]
\centering
\renewcommand{\arraystretch}{1.3}
\begin{tabular}{|c|c|}
\hline
\textbf{Case} & \textbf{Condition} \\
\hline
I & $|\tau|>p$ \\
\hline
II & $|\tau|=p$ \\
\hline
III & $|\tau|<p$ \\
\hline
\end{tabular}
\caption{Classification of the different cases.}
\label{Tab:1}
\end{table}

\subsubsection*{Case I: $|\tau|>p$}

The leading behaviour depends on the largest cycle appearing in $\tau$.\\

\begin{table}[h!]
\centering
\renewcommand{\arraystretch}{1.5}
\resizebox{\textwidth}{!}{%
\begin{tabular}{|c|c|c|c|c|}
\hline
\textbf{Condition} &
\textbf{Highest power of} $n$ & \textbf{Leading cycle} &
$B(\rho)$ & $B$ \textbf{minimum?} \\
\hline
$\tau$ contains a $p$-cycle &
$p$ & $\rho = (\tau\setminus \tau_i ) $ &
$B(\tau)-(p-1)$ & Yes\\
\hline
$\tau$ contains a cycle of length $>p$ &
$p-1$ & $\rho = (\tau \setminus \tau_{i}) \cup (\tau_i - p + 1) $ &
$B(\tau)-(p-1)$ & Yes\\
with $\tau_i \neq p$ for all $i$ &&&&\\
\hline
All cycles satisfy $\tau_i<p$ &
$p-L$ & $\rho = \big( \tau \setminus \cT \big) \cup \Big( \sum_{ I \in \cL } \tau_{I} - (p-L) \Big) $  &
$B(\tau)-(p-1)+2(L-1)$ & Yes \\
\hline
\end{tabular}}
\caption{Summary for $|\tau|>p$. $L$ denotes the minimum number of cycles of $\tau$
required to accommodate all $p$ points of the cycle $(p)$. For the case of $\tau_i < p$ for all $i$, the leading cycle type $\rho$ need not be unique as discussed at the end of Proposition \ref{Proptauilp}.}
\label{Tab:2}
\end{table}

\subsubsection*{Cases II and III}

Cases II and III are for when the support of $\tau$ contains at most $p$ points. For $|\tau|<p$, part of the support of the $p$-cycle lies outside the support of $\tau$, but the resulting leading contribution is otherwise identical.\\

\begin{table}[h]
\centering
\renewcommand{\arraystretch}{1.4}
\begin{tabular}{|c|c|c|c|c|}
\hline
\textbf{Case} &
\textbf{Highest power of} $n$ &
\textbf{Leading cycle} &
$B$ & $B$ \textbf{minimum?} \\
\hline

\begin{tabular}{|c|c|}
\hline
$|\tau|=p$ & $\tau=(p)$\\
\cline{2-2}
           & $\tau\neq(p)$\\
\hline
\end{tabular}
&
\begin{tabular}{c}
$p$\\
$B(\tau)$
\end{tabular}
&
\begin{tabular}{c}
Identity\\
$\rho = (p-B(\tau))$
\end{tabular}
&
\begin{tabular}{c}
$0$\\
$(p-1)-B(\tau)$
\end{tabular}
& Yes\\
\hline
$|\tau|<p$
&
$B(\tau)$
&
$\rho = ( p-B(\tau) )$
&
$(p-1)-B(\tau)$ & Yes
\\
\hline
\end{tabular}
\caption{Summary of the cases $|\tau|\le p$.}
\label{Tab:3}
\end{table}


As can be seen from the above summary (or from (\ref{eq:kmaxeqpminL}) and (\ref{eq:mmaxtaugreaterp})) for all cases except where $\tau$ contains a $p$-cycle, $k_{\max} = m_{\max}$.  In Appendix \ref{Secondineq}, we derive the inequality (\ref{eq:kleqmA2app}), $k\leq m$. When $k=k_{\max}$, this inequality forces $m=m_{\max}$.

In the case where $\tau$ does contain a $p$-cycle, we again appeal to Appendix \ref{Secondineq}, where we derived $k\leq m+1$. We know that $k_{\max}=p$. Thus, when $k=k_{\max}$, this inequality becomes $p-1\leq m$. When $\tau$ contains a $p$-cycle, (\ref{eq:mmax}) gives $m_{\max} = p-1$. Then,
\begin{equation}
    p-1\leq m\leq m_{\max}\leq p-1,
\end{equation}
which again forces $m=m_{\max}$.

Thus, every cycle type occurring in the product for which $k=k_{\max}$ contributes to the minimal branching-number sector. This confirms Theorem \ref{MaxnMinBranchingNum} for the case $\sigma=(p)$.

\newpage

\section{Decomposition of $C_{(p)} \cdot C_{\tau}$}\label{BranNumDecomSec}

\subsection{Constraining the degree}

The decomposition of $C_{(p)} \cdot C_{\tau}$ according to branching number is
\bea
\label{eq:Branchingnumdecomp}
	C_{(p)} \cdot C_{\tau} = \sum^{m_{max}}_{m=0} \sum\limits_{\substack{ \rho \\ B(\rho) = B_{max} - 2m }} q^{\rho}_{(p) , \tau}(n) C_{\rho} 
\eea
where $B_{max} = p-1 + B(\tau)$, and from (\ref{eq:mmax}), $m_{max} \leq \min\big( p-1 , B(\tau) \big)$. In the sector $m$ all cycle types have $B(\rho) = B_{max} - 2m$. Following the results in Appendix \ref{Secondineq}, the degree in $n$ of the cycle types appearing are constrained by how much their branching number has decreased from $B_{max}$. This is precisely measured by the integer $m$:
\bea
	&&\hbox{Sector $m < p-1$, or $\tau_i \neq p$ for all $i$}, \qquad \hspace{20pt} d^{\rho}_{(p),\tau} \leq m\\ 
	&&\hbox{Sector $m = p-1$, and $\tau_i = p$ for some $i$,} \qquad d^{\rho}_{(p),\tau} \leq p.  
\eea
In section \ref{Leadingnsec}, we established precisely when $d^{\rho}_{(p),\tau}$ was equal to $p$ and when it was equal to $p-1$. For example, specialising the decomposition (\ref{eq:Branchingnumdecomp}) to the case where $\tau = (p)$, $m_{\mathrm{max}} = p-1$ and 
\bea
\label{eq:secmeqlessthanpm1}
	&&\hbox{Sector $m < p-1$} \qquad d^{\rho}_{(p),(p)} \leq m,\\
\label{eq:secmeqpm1}
	&&\hbox{Sector $m = p-1$} \qquad d^{\rho}_{(p),(p)} = p.
\eea 
Lastly, we stated in section \ref{FHproductformBdef} that \cite{CGS} give an upper bound for a structure constant degree in the form of (\ref{eq:upperboundCGS}). Substituting the expression for $B(\rho)$ into this bound gives
\bea
	d^{\rho}_{(p) , \tau} \leq m + 1 + \ell(\tau) - \ell(\rho),
\eea
where we used that $\ell(\sigma) = 1$. In our analysis below, we achieve a tighter bound on $d^{\rho}_{(p) , \tau}$.

\subsection{Decomposition of $C_{(p)} \cdot C_{(p)}$}

In a given sector $m$, we use the FH formula (\ref{eq:FHformuladeg}) to derive an upper bound on the degree of all cycle types contributing in terms of $m$ and $\ell(\rho)$. We then use this bound to identify the cycle types $\rho$, as well as their corresponding $n$ degree, contributing in the given sector. Based on this, we present a theorem that all cycle types in sector $m$ obeying the upper bound are realized in the product. We then present an algorithm that fully determines the cycle types and corresponding degree of their structure constants in $C_{(p)} \cdot C_{(p)}$. The computational evidence supporting this algorithm is given in the appendices \ref{lowdegcomputationsD1} where we compute $C^{2}_{(p)}$ for $p = 2 , 3, \cdots ,9$.

In Appendix \ref{3rdineq}, we derived the inequality (\ref{eq:Secineqhurwitz}),
\bea
	|d_1 \cap d_2| \geq m+1,
\eea
where $|d_1 \cap d_2| \geq 1$. We treat the case $|d_1 \cap d_2| = 0$ separately below. Now,
\bea
	 | d_1 \cup d_2|  = |\sigma| + |\tau| - |d_1 \cap d_2|   = 2p - |d_1 \cap d_2| 
\eea
So, 
\bea
 | d_1 \cup d_2| \leq 2p - (m+1).
\eea
Now, the FH formula \cite{FH1959} says
\bea
	d^{\rho}_{(p),(p)}= \hbox{Max}\left[  | d_1 \cup d_2|  - |\rho| \right],
\eea
and in the $m$ sector,
\bea
	d^{\rho,m}_{(p),(p)}= \hbox{Max}\left[  | d_1 \cup d_2|  - |\rho| \right] &\leq& 2p - (m+1) - |\rho| \nonumber \\
				&=& 2p - (m+1) - B(\rho) - \ell(\rho)\\
				&=& 2p - (m+1) - 2(p-1) + 2m - \ell(\rho)\nonumber\\
				&=& m+1 - \ell(\rho).\nonumber
\eea
In the third line above, we used the fact that all $\rho$ in this sector have $B(\rho) = 2(p-1) - 2m$. We thus find,
\bea
\label{eq:degasfuncofrho}
	d^{\rho,m}_{(p),(p)} \leq (m+1) - \ell(\rho).
\eea
We can reorganise (\ref{eq:degasfuncofrho}) to arrive at the following constraint for $\ell(\rho)$:
\bea
\label{eq:consonellrho}
	\boxed{\ell(\rho) \leq (m+1) - d^{\rho,m}_{(p),(p)}. }
\eea
Thus, we see that for sector $ 0 \leq m < p-1$, $\rho$ with the maximum degree satisfies $\ell(\rho) \leq 1$. This uniquely identifies $\rho = (2p-1-2m)$. If the degree of a $\rho$ decreases by 1, the upper bound on $\ell(\rho)$ is allowed to increase by 1. As the degree decreases the largest possible length of $\rho$ increases. This is shown in Table \ref{Tab:ellrhoconstrant}. In sector $m=p-1$, $\ell(\rho) \leq 0$. This uniquely identifies $\rho = \emptyset$ which is consistent with our results of section \ref{sectaueqp}.  
\begin{table}[h]
\centering
\renewcommand{\arraystretch}{1.3}
\begin{tabular}{|c|c|}
\hline
$\mathrm{Degree}$ & Constraint on $\ell(\rho)$  \\
\hline
 $m$ & $\ell(\rho) \leq 1$ \\
\hline
 $m-1$& $\ell(\rho) \leq 2$ \\
\hline
  $m-2$& $\ell(\rho) \leq 3$ \\
\hline
$\vdots$ & $\vdots$ \\
\hline
1 & $\ell(\rho) \leq m$ \\
\hline
0 & $\ell(\rho) \leq m + 1$ \\
\hline
\end{tabular}
\caption{In the $m$th sector, $ 0 \leq m < p-1$, all $\rho$ have $B(\rho) = 2(p-1)-2m$. The highest possible degree is $m$ }
\label{Tab:ellrhoconstrant}
\end{table}

\textbf{Comment} \begin{itemize}
  \item There is one cycle type not accounted for in this description. For $m=0$, we know $d^{\rho}_{(p),(p)} = 0$ for all $\rho$ in this sector. This means that $\ell(\rho) \leq 1$. The only possible cycle type with the correct $B$ is the single cycle $\rho = (2p-1)$. However, we can have a case where $|d_1 \cap d_2|  = 0$. Then by Corollary \ref{Corollory1Disjointsupports}, the cycle type must be $C_{(p,p)}$. Thus, in the $m=0$ sector, only two cycle types appear:
\bea
	m=0, \qquad \{C_{(p,p)} , C_{(2p-1)}\}.
\eea
\end{itemize}

Based on our computational evidence in Appendix \ref{lowdegcomputationsD1} the conditions discussed here otherwise account for all other cycle types contained in the product. We can therefore propose an algorithm.

\subsubsection{Algorithm}\label{ExplicitConstructionTheorem}

\paragraph{Cycle types appearing in $C^{2}_{(p)}$:}

In sector $m$, where $0 \leq m \leq p-1$, the branching number of the cycle types appearing is $B(\rho) = B(\rho)_m = 2(p-1) - 2m$. 
\begin{tcolorbox}
\begin{theorem}\label{AllcycletypesarerealizedCpsq}
In sector $m$, where $0\leq m\leq p-1$, all cycle types $\rho$ having branching number $B(\rho)=2(p-1)-2m$ and satisfying $\ell(\rho)\leq m+1$ are realized in $C_{(p)}^2$. The degrees of their corresponding structure constants are given by $d^\rho_{(p),(p)}=m+1-\ell(\rho)$.
\end{theorem}
\end{tcolorbox}
\paragraph{Algorithm:}

\begin{itemize}
  \item For $0 \leq m \leq p-2$:

\begin{enumerate}
  \item Begin at $i = 0$
  \item Degree $m-i$: Find all partitions $\rho$ with $B(\rho) = 2(p-1)-2m$ and exactly $\ell(\rho) = i+1$ parts, each $\geq 2$.
  \item Increment $i$ by 1 and repeat until $i = m$.
  \item Special case $m = 0$: The sector additionally contains $C_{(p,p)}$ which is included by hand via Corollary \ref{Corollory1Disjointsupports}.
\end{enumerate}
  \item For $m = p-1$: 
  \begin{enumerate}
  \item The sector contains exactly $\rho = \emptyset$, with $\ell(\emptyset) = 0$ and degree $p$ according to equation (\ref{eq:secmeqpm1}) which is consistent with (\ref{eq:consonellrho})\footnote{Indeed $\rho = \emptyset$ is the unique cycle type whose $\ell(\rho) \leq p$, \emph{and} $B(\rho) = 0$.}.
\end{enumerate}
\end{itemize}
\paragraph{Construction of cycle type $\rho$:}

We give a construction of permutations $\alpha$ and $\beta$, both with cycle type $(p)$, such that $\alpha\beta$ has cycle type $\rho = (\rho_1 , \cdots , \rho_{\ell})$, branching number $B(\rho) = B_{max} - 2m$, where $B_{max}= 2(p-1)$, and $\ell = m+1 - d$ number of parts. We also have $0 \leq m \leq p-1$, and the reduced cycle type of $\rho$ is again denoted by $\tilde{\rho}.$

Begin with
\bea
	d_1 \cap d_2 = \{ c_1 , \cdots , c_d , c_{d+1} , \cdots c_{d+\ell} \}
\eea
The number of points in this intersection is $ d+\ell = m+1$. Let the points $c_1 , \cdots c_d$ be fixed points under $\alpha\beta$. Then, take
\bea
	\alpha &=& \big( c_1 , \cdots , c_d , c_{d+1} ,  \mathcal{I}_{d+1} , c_{d+2} , \mathcal{I}_{d+2} , \cdots , c_{d+\ell} , \mathcal{I}_{d+\ell} \big),\\
	\beta &=& \big( \mathcal{J}_{d+\ell} ,  c_{d+\ell} , \cdots ,  \mathcal{J}_{ d + 2 } , c_{ d + 2 } ,  \mathcal{J}_{d + 1} , c_{d + 1} , c_d ,  \cdots , c_{1} \big),
\eea
where $\mathcal{I}_{i+d}$ is a string of points belonging to $d_1$ all distinct from each other, as well as distinct from all the common points $c_{i}$. The length of the string $\mathcal{I}_{i+d}$ is $a_{i+d}$. Similarly, $\mathcal{J}_{i+d}$ is a string of points belonging to $d_2$ all distinct from each other, and also distinct from all common points $c_{i}$. The length of the string $\mathcal{J}_{i+d}$ is $b_{i+d}$. Multiplying $\alpha$ and $\beta$ gives
\bea
	\alpha\beta = \big( c_{d+1}, \mathcal{I}_{d+1} , \mathcal{J}_{d+1} \big)  \big( c_{d+2}, \mathcal{I}_{d+2} , \mathcal{J}_{d+2} \big) \cdots  \big( c_{d+\ell}, \mathcal{I}_{d+\ell} , \mathcal{J}_{d+\ell} \big).
\eea
Thus, $\alpha\beta$ has the correct number of cycles, $\ell$. To obtain the correct lengths of the above cycles, we require the lengths of $\mathcal{I}_i$  and $\mathcal{J}_i$ to satisfy 
\bea
	a_{d+1} + b_{d+1} &=& \tilde{\rho}_{1}\nnm\\
\label{eq:constraintsonaandb}
			&\vdots& \\
	a_{d+\ell} + b_{d+\ell} &=& \tilde{\rho}_{\ell}.\nnm	
\eea
We require $\alpha$ to be a $p$-cycle. We thus choose the set $a_{d+i}$ such that
\bea
	d+\ell + \sum^{\ell}_{i = 1}a_{d+i} = p,
\eea
which is always possible since $p \geq m+1 = d+\ell$. For any choice of $a_{d+i}$ satisfying these constraints, the length of $\beta$ is also $p$. To see this, note that
\bea
	 \sum^{\ell}_{i = 1} (a_{d+i} + b_{d+i} ) =  \sum^{\ell}_{i = 1} \tilde \rho_{i} =  B(\rho). 
\eea
Then,
\bea
	d+\ell + \sum^{\ell}_{i = 1}b_{d+i} &=& d+\ell + B(\rho) - \sum^{\ell}_{i = 1}a_{d+i}\nnm\\
				&=&  d+\ell  + 2\big[p - (m+1) \big] - \sum^{\ell}_{i = 1}a_{d+i}\\
				&=& 2p - \big(d + \ell\big) - \sum^{\ell}_{i = 1}a_{d+i}\nnm\\
				& = & 2p - p = p.\nnm
\eea
The above construction therefore realizes every cycle type $\rho$ with branching number $B(\rho)=2(p-1)-2m$ and $\ell(\rho)\leq m+1$, with exactly $d=m+1-\ell(\rho)$ generated fixed points. 
\paragraph{Comments}
\begin{itemize}
  \item We demonstrate this construction for $m=0$. For $m=0$, we know that $d = 0$ and, from (\ref{eq:consonellrho}), we get $\ell = 1$. Then
  \bea
  	\alpha = \big( c_{d+1} , \mathcal{I}_{d+1} \big), \qquad \beta = \big(  \mathcal{J}_{d+1} , c_{d+1}  \big).
  \eea
  Then
  \bea
  	\alpha\beta &=& \big(  c_{d+1} , \mathcal{I}_{d+1} ,  \mathcal{J}_{d+1} \big)\\
	p &=& 1 + a_{d+1} = 1 + b_{d+1}
  \eea
  Solving for $a_{d+1}$ and $b_{d+1}$, and substituting into constraints (\ref{eq:constraintsonaandb}) gives
  \bea
  	\tilde \rho_{1} = 2(p-1) = B_{max},
  \eea
  as expected. 
 \item For $m = p-1$, we know that $d = p$. From (\ref{eq:consonellrho}) we get $\ell = 0$. Then,
  \bea
  	\alpha = (c_{1} , \cdots , c_{p}), \qquad \beta = (c_{p} , \cdots , c_1) = \alpha^{-1},
  \eea 
  which gives the cycle type $\emptyset$ as expected. 
  \item The $a_i$ and/or $b_i$ can be zero in which case the corresponding strings $\mathcal{I}_i$, $\mathcal{J}_i$ are empty.
   \item  A closely related problem was studied by Boccara in \cite{Boccara1,Boccara2}, where necessary and sufficient conditions for a permutation to admit a factorization into a $p$-cycle and a $q$-cycle were established, together with results concerning the enumeration of such factorizations. It would be interesting to investigate whether the framework developed in these papers can be extended to the more general product $C_{(p)}\cdot C_\tau$ and, in particular, whether an alternative proof of Theorem 1 can be obtained within this framework. The results of Boccara also could provide an alternative approach to the classification of cycle types appearing in $C_{(p)}^2$. Our approach was motivated by the study of monomial bases in \cite{KempRamgoolam2026, RamStud} and emphasizes the relationship between branching
number, generated fixed points and the polynomial dependence of the FH structure constants on $n$. 
\end{itemize}
\paragraph{Example}
  \bea
  	p = 10, \qquad B(\rho) = 10, \qquad m = 4
  \eea
  Consider $\tilde \rho = (3,3,2,2)$ with $\ell = 4$. From $d+\ell = m+1$, we have that $d=1$. One possible way to satisfy the constraints (\ref{eq:constraintsonaandb}) is to take
   \bea
  && 	\mathcal{I}_2 = \{ i_2  \}, \qquad \mathcal{J}_2 = \{ j_2 , j_3  \}, \qquad a_{2} + b_{2} = 3\nnm\\
  && 	\mathcal{I}_3 = \{ i_3  \}, \qquad \mathcal{J}_3 = \{ j_4 , j_5  \}, \qquad a_{3} + b_{3} = 3\nnm\\
  && 	\mathcal{I}_4 = \{ i_4, i_5 \}, \qquad \mathcal{J}_4 = \{   \}, \qquad a_{4} + b_{4} = 2\nnm\\
  && 	\mathcal{I}_5 = \{ i_6  \}, \qquad \mathcal{J}_5 = \{ j_6  \}, \qquad a_{5} + b_{5} = 2\nnm
   \eea
    Then,
    \bea
  	\alpha &=& \big( c_1 ,  c_2 , \mathcal{I}_{2} , c_3 , \mathcal{I}_{3} , c_4 , \mathcal{I}_{4}  , c_5 , \mathcal{I}_{5}   \big)\\
	\beta &=& \big(  \mathcal{J}_{5} , c_5 ,  \mathcal{J}_{4} , c_4 ,  \mathcal{J}_{3} , c_3 , \mathcal{J}_{2} , c_2 , c_1  \big),
   \eea
   giving
   \bea
   	\alpha\beta = \big( c_2 , i_2   , j_2 , j_3 \big) \big( c_3 , i_3 , j_4  , j_5 \big) \big( c_4 , i_4 , i_5  \big) \big( c_5 , i_6 , j_6  \big).
   \eea

\subsubsection{The genus expansion of the structure constant}

\paragraph{Exploring the formula (\ref{eq:GenFPmellgammag}) for $C^{2}_{(p)}$.}  An interesting equation derived in Appendix \ref{Secondineq} is (\ref{eq:GenFPmellgammag}), which relates the number of generated fixed points, integer $m$, the number of non-trivial cycles of $\gamma|_{\Omega}$ and genus $g$. Recall that $\Omega$ is the orbit of the subgroup $\langle\alpha,\beta\rangle$, as defined in Appendix \ref{Bminproof}. One immediate consequence of this formula is that we can express the degree of the structure constant $q^{\rho}_{(p),\tau}$ in terms of the genus $g$. Using (\ref{eq:maxk}),
\bea
	d^{\rho}_{p,\tau} = m+1 - \min_{\substack{ \alpha \sim (p),\;\beta \sim \tau\\ \operatorname{type}_{\mathrm{nt}}(\alpha\beta)=\rho}} \Big( \ell_{\Omega}(\gamma) + g \Big).
\eea
For $C_{(p)}\cdot C_{\tau}$, there could be cycles in $\beta$ that $\alpha$ does not touch. Thus, $|\Omega| \leq |d_1 \cup d_2|$, and $\ell_{\Omega}(\gamma)\leq\ell(\rho)$. In the case of $C_{(p)}^2$, provided that the supports overlap, $d_1\cap d_2\neq\emptyset$, the single non-trivial cycle of $\beta$ necessarily intersects $d_1$. Consequently, $\Omega=d_1\cup d_2$, and all non-trivial cycles of $\gamma$ belong to $\Omega$. It follows that $\ell_{\Omega}(\gamma)=\ell(\rho)$,
and
\begin{equation}
\label{eq:kintomellrhog}
    k = m+1-\ell(\rho)-g.
\end{equation}

\paragraph{Genus expansion of $q^{\rho}_{(p),(p)}(n) $.} In (\ref{eq:kintomellrhog}) note that for a fixed $m$ and fixed $\rho$, $k$ only depends on $g$. In Section \ref{ExplicitConstructionTheorem}, we have shown that every cycle type $\rho$ having branching number $B(\rho)=2(p-1)-2m$ and satisfying $\ell(\rho)\leq m+1$ is realised in $C_{(p)}^2$ and that its corresponding structure constant has degree exactly $d^{\rho}_{(p),(p)}=m+1-\ell(\rho)$. Then formula (\ref{eq:kintomellrhog}) becomes $k = d^{\rho}_{(p),(p)} - g$, and an upper bound for $g$ is
\bea
 d^{\rho}_{(p),(p)} \geq g.
 \eea
 There is another upper bound for $g$ that can be obtained from equation (\ref{eq:m-pr}): $m = p-r-g$. Since $r\geq 1$, we obtain 
\bea
p-1-m \geq g.
 \eea 
From these two upper bounds, we can simply take the minimum. Now we can write the structure constant $q^{\rho}_{\sigma,\tau}$ in (\ref{eq:FinalProductonCscoeff1}) for $\sigma = \tau = (p)$ as an expansion in genus $g$:
\bea
\label{eq:genusexpansionforq}
	q^{\rho}_{(p),(p)}(n) = \sum\limits^{\min \{d , p-1-m\}}_{g = 0} f^{\rho \cup 1^{d-g}}_{(p),(p)}\binom{n-|\rho|}{d-g},
\eea
where $d =  d^{\rho}_{(p),(p)}$ is the degree of the structure constant. 

Based on our computational results for $p=2,3,\ldots,9$, we observe that, for fixed $p$ and $\rho$ arising from overlapping supports, the upper bound on the genus in (\ref{eq:genusexpansionforq}),
\[
g_{\max}=\min\{d,p-1-m\} , 
\]
is always attained. Furthermore, every genus in (\ref{eq:genusexpansionforq}) is realised. I.e., for every $g$ satisfying $0\leq g\leq g_{\max}$, the constant $f^{\rho \cup 1^{d-g}}_{(p),(p)} \neq 0$. It would be interesting to establish these observations analytically for arbitrary $p$.

\paragraph{Leading contributions and genus zero.}

For a fixed cycle type $\rho$ arising from overlapping supports, we have established that $k=d^\rho_{(p),(p)}-g$. Consequently, configurations generating the maximum number of fixed points for a given cycle type $\rho$ necessarily have genus zero. Conversely, every genus-zero configuration contributing to $\rho$ generates precisely $d^\rho_{(p),(p)}$ fixed points. Thus, the leading power of $n$ in every structure
constant is determined entirely by genus-zero configurations. Each successive increase in genus by one reduces the degree of the corresponding binomial contribution by one. 

Table \ref{Tab:LeadingPowerCpsq} shows the highest power of $n$, as well as, the corresponding unique cycle type for each branching number sector $m$ contributing to $C^{2}_{(p)}$. The $m=0$ sector has the additional $(p,p)$ cycle type contributing. 
\begin{table}[htp!]
\footnotesize
\caption{$C^{2}_{(p)}$ table showing branching number range, highest degree in $n$ and corresponding cycle type $\rho$ for each branching number.}
\begin{center}
\begin{tabular}{|c|c|c|c|c|c|c|c|}
\hline
$B(\rho)$ & $2p-2$ & $2p-4$ & $\cdots$ & 6 & 4 & 2 & 0\\
\hline
$m$  & 0 & 1 & $\cdots$ & $p-4$ & $p-3$ & $p-2$ & $p-1$\\
\hline
Max $n$ & 0 & 1 & $\cdots$ & $p-4$ & $p-3$ & $p-2$ & $p$\\
\hline
Corresp. $\rho$ & $\{ (p,p),(2p-1) \}$ & $(2p-3)$ & $\cdots$ & $(7)$ & $(5)$ & $(3)$ & $\emptyset$\\
\hline
\end{tabular}
\end{center}
\label{Tab:LeadingPowerCpsq}
\end{table}
\begin{tcolorbox}
\begin{corollary}\label{Corollory2FullCsqpexp}
Combining Theorem \ref{AllcycletypesarerealizedCpsq} with the genus expansion
(\ref{eq:genusexpansionforq}), we obtain the following decomposition
of $C_{(p)}^2$ according to branching number and genus:
\begin{equation}
\boxed{
C_{(p)}^2 =
2C_{(p,p)}
+\sum_{m=0}^{p-1}
\sum_{\substack{
\rho\\
B(\rho)=2(p-1)-2m\\
\ell(\rho)\leq m+1
}}
\bigg(
\sum_{g=0}^{\min\{d,p-1-m\}}
f^{\rho\cup 1^{d-g}}_{(p),(p)}
\binom{n-|\rho|}{d-g}
\bigg)C_\rho .
}
\label{eq:FullGenusDecomposition}
\end{equation}
The first term corresponds to configurations with disjoint
supports, while the remaining terms correspond to configurations
with overlapping supports.
\end{corollary}
\end{tcolorbox}
We have thus obtained a complete classification of the cycle types contributing to $C^{2}_{(p)}$ according to branching number and genus.

\subsection{Decomposition of $C_{(p)} \cdot C_{\tau}$}\label{CpCtaudecomp}

In this section we derive a natural generalisation of (\ref{eq:degasfuncofrho}) for the case $C_{(p)} \cdot C_{\tau}$. For $C_{(p)} \cdot C_{\tau}$, the upper bound we derive in (\ref{eq:degCpCtauuppbound}) on the degree in a fixed sector $m$ is given in terms of $m$, $\ell(\tau)$ and $\ell(\rho)$. Although we cannot fully determine the cycle types, once we specify the degree in the $m$ sector, the upper bound allows us to determine the maximum number of parts of any $\rho$.

In sector $m$ we can again apply inequality (\ref{eq:Secineqhurwitz}),
\bea
	|d_1 \cap d_2| \geq m + 1, 
\eea
along with using
\bea
	d^{\rho}_{(p) , \tau}= \hbox{Max}\left[ | d_1 \cup d_2 | - | \rho | \right],
\eea
where $| d_1 \cup d_2 | = p + |\tau| - | d_1 \cap d_2 | \leq p + |\tau| - (m + 1) $. Again, we first consider $|d_1 \cap d_2| \geq 1$ with the 0 case treated separately. The degree for any $\rho$ in this sector is given by
\bea
	d^{\rho}_{(p) , \tau} &\leq& p + |\tau| - (m + 1) - |\rho| \\
				&=& p + |\tau| - (m + 1) - B(\rho) - \ell(\rho) \\
				&=& p + |\tau| - (m + 1) - (p-1) - B(\tau) + 2m - \ell(\rho)\\
				&=& m + |\tau| - |\tau| + \ell(\tau) - \ell(\rho)\\
				&=& m + \ell(\tau) - \ell(\rho)
\eea
Thus, we find
\bea
\label{eq:degCpCtauuppbound}
	 d^{\rho}_{(p) , \tau} \leq  m + \ell(\tau) - \ell(\rho),
\eea
which we can reorganise as follows,
\bea
\label{eq:degCpCtauuppbound2}
	\boxed{ \ell(\rho) \leq \big(  m + \ell(\tau)\big) - d^{\rho}_{(p) , \tau}.}
\eea
\textbf{Comments:} \begin{itemize}
  \item This applies to all sectors $m$ from $0$ to $m_{max}$ and for all cases $|\tau| > p, |\tau| = p, |\tau | < p$. The only exception is in the $m=0$ sector, where $d^{\rho}_{(p) , \tau} = 0$ for all $\rho$. We can again have $|d_1 \cap d_2| = 0$ which results in the cycle type $\rho = \tau \cup (p)$ appearing in the product. For this $\rho$, we have $\ell(\rho) = \ell(\tau) + 1$.
  \item If $\tau_{i}\neq p$ for all $i$, then for a cycle type in sector $0 \leq m \leq m_{max}$, the possible degrees of its structure constant are constrained to lie in the range $0\leq d^\rho_{(p),\tau}\leq m$. For each possible value of the degree, (\ref{eq:degCpCtauuppbound2}) provides an upper bound on $\ell(\rho)$. Inequality (\ref{eq:degCpCtauuppbound2}) gives
\bea
	d^{\rho}_{(p),\tau} &=& m \qquad \hspace{20pt} \Rightarrow \qquad  \ell(\rho) \leq \ell(\tau),\nnm\\
\label{eq:ellrhoineqptau}
	d^{\rho}_{(p),\tau} &=& m - 1   \qquad \Rightarrow \qquad  \ell(\rho) \leq \ell(\tau) + 1,\\
	d^{\rho}_{(p),\tau} &=& m - 2   \qquad \Rightarrow \qquad  \ell(\rho) \leq \ell(\tau) + 2\nnm\\
		&\vdots& \nonumber\nnm
\eea
Thus, in sector $m$ the degree of the structure constants, along with $\ell(\tau)$, serves to place an upper bound on the length of the corresponding cycle types. As the degree decreases, this upper bound increases.
  \item Result (\ref{eq:degCpCtauuppbound2}) is also consistent with our results in section \ref{SecCasetaubigp} and \ref{sectaueqp} for the case of $\tau_i = p$ for some $i$. If $\tau_i = p$ for some $i$, then $m_{\mathrm{max}} = p-1$. Then, in sector $m_{\mathrm{max}}$, sections \ref{SecCasetaubigp} and \ref{sectaueqp} tell us that $\max\limits_{\rho : B(\rho) = B_{\min}} d^{\rho}_{(p) , \tau} = p$. The inequality (\ref{eq:degCpCtauuppbound2}) gives
\bea
	\ell(\rho) \leq \ell(\tau) - 1,
\eea
which is consistent with the previous result that $\rho = \tau \setminus (p)$.
\end{itemize}
The examples computed in Appendix \ref{CpCtauexamples} illustrate these results.

\section{Discussion}

In this work we studied the $n$ dependence of structure constants appearing in products of conjugacy class sums in the centre of the symmetric group algebra. We described a close connection between the degree of the structure constants of cycle types contributing to $C_{\sigma}\cdot C_{\tau}$ and the branching number of the corresponding cycle types. The cycle types were classified according to their branching numbers and the degree of the structure constants is controlled by how much the branching number has decreased from the maximum. For $\sigma = (p)$ we have made these statements explicit. We determined the leading power of $n$ contributing to $C_{(p)}\cdot C_{\tau}$ based on $p$ and the combinatorics of $\tau$. Furthermore, we established that every cycle type occurring in the product having the highest power of $n$ appears in the sector of minimum branching number. More generally, for the degree of any structure constant in any given sector we derived an upper bound  which depended on $m$, $\ell(\tau)$ and $\ell(\rho)$. This allowed us to constrain the possible cycle types appearing in the product, and for $\sigma = \tau = (p)$, allowed us to fully determine the cycle types. It would be interesting to generalise all of these results to arbitrary products $C_{\sigma} \cdot C_{\tau}$.

The work of \cite{KempRamgoolam2026} introduced a new basis comprised of monomials in the generating elements of the centre of the symmetric group algebra. The analysis and results presented in this paper may be useful for studying the large $n$ limit of the monomial bases. A better understanding of this limit may be relevant, for instance, to the physics of LLM geometries in the $1/2$-BPS sector of $\mathcal{N} = 4$ SYM theory, where $n$ is $O(N^2)$, and $N$ is large \cite{LLM}. Our results may also prove useful in studying the large $n$ behaviour of correlation functions of the gauge-invariant operators in the presence of witness fields considered in \cite{RamSword}. 

A natural next step is to apply the results of this paper to determine the leading large-$n$ behaviour of powers of the generating class sum elements $C_{(p)}^a$. The monomial basis constructed in  \cite{KempRamgoolam2026} for $\mathcal{Z}(\mathbb{C}[S_n])$ consists of elements of the form $\prod_i C_{(i)}^{a_i}$, and the broader objective is to develop a systematic description of the large $n$ behaviour of these monomials. For even powers of a generating element, the leading contribution is the identity class with degree $ap/2$. This degree can be realised by arranging the $a$ permutations into $a/2$ inverse pairs with mutually disjoint supports. The corresponding problem for odd powers seems to be more subtle. A systematic classification of these leading configurations, and their extension to general monomials in the generating class sum elements, is left for future work.

The results presented in this paper also admit a natural topological interpretation. A transitive pair of permutations can be represented by a connected bipartite ribbon graph embedded in an orientable surface of genus $g$, with the cycles of the two permutations corresponding to vertices and the cycles of their product corresponding to faces \cite{RibbonGraphbook, GelRam}. The Hurwitz inequalities derived in Appendix \ref{Bminproof} follow from the non-negativity of the genus in the Riemann–Hurwitz formula. In the particular case of $C_{(p)}^2$, we have shown that, for a fixed cycle type $\rho$ arising from overlapping supports, the corresponding structure constant admits a genus expansion. In particular, its leading large $n$ contribution is determined entirely by configurations with genus zero. Increasing the genus by one reduces the degree of the corresponding binomial contribution by one. This establishes a direct connection between the topology of the associated surface and the $n$ dependence of the structure constant. It would be interesting to investigate how this connection generalises to arbitrary products of class sum elements and, more generally, to the monomial bases considered in \cite{KempRamgoolam2026}. We leave this for future work.

\paragraph{Acknowledgments}
The author acknowledges the use of OpenAI's ChatGPT as an AI-assisted research tool throughout the development of this work. ChatGPT was used to assist in exploring mathematical ideas, developing and critically examining mathematical arguments, identifying relevant literature, and checking the consistency of analytical and computational results. It also assisted in the development of the Python code accompanying the ArXiv submission of this paper, as well as in the revision of the manuscript. The author takes full responsibility for the mathematical results, computational code and scientific content of this work.
\appendix 

\section{Useful Hurwitz inequalities }\label{Bminproof}

\subsection{First inequality }

Let $\alpha$ be a $p$-cycle with
\[
d_1=\operatorname{supp}(\alpha),
\qquad |d_1|=p,
\]
and let $\beta$ be a permutation. Suppose that $d_1$ meets exactly $r$ cycles of $\beta$, where the cycle decomposition of $\beta$ is understood to include $1$-cycles. Denote these cycles by
\[
\beta_1,\ldots,\beta_r.
\]
For each cycle $\beta_i$ of the above set, let $\Omega_i$ denote the set of points belonging to that cycle, and define
\[
\Omega=\bigsqcup_{i=1}^r \Omega_i,
\qquad
T=|\Omega|.
\]
Since the cycle decomposition of $\beta$ includes trivial cycles, every point of $d_1$ belongs to exactly one of these $r$ cycles. Then, by construction,
\[
d_1\subseteq\Omega,
\qquad
\hbox{and}\qquad d_1 = \bigsqcup^{r}_{i=1}(d_1 \cap \Omega ), \quad d_1\cap\Omega_i\neq \emptyset,
\qquad i=1,\ldots,r.
\]
\textbf{Comment:} It is important to distinguish $\Omega$ from the support of a
permutation. We regard $\alpha$ and $\beta$ as permutations of the common finite set $\Omega$. Thus, although $\operatorname{supp}(\alpha)=d_1$, $\alpha$ acting on $\Omega$ consists of a single $p$-cycle and $T-p$ fixed points. Similarly, $\beta$ has precisely $r$ cycles on $\Omega$, where some of these cycles may be $1$-cycles.

Since the $p$-cycle $\alpha$ intersects every cycle $\beta_i$, the subgroup $\langle\alpha,\beta\rangle$ acts transitively on $\Omega$. Indeed, $\beta$ connects every point of each $\Omega_i$ to a point of
$d_1$, while $\alpha$ connects all points of $d_1$ to one another. Hence any point of $\Omega$ can be reached from any other point of $\Omega$ by the action of elements of $\langle\alpha,\beta\rangle$. We may therefore apply the Riemann-Hurwitz formula (equation (1.1) of \cite{CoriHet}),
\begin{equation}
 c_{\Omega}(\alpha)+c_{\Omega}(\beta)
 +c_{\Omega}(\alpha\beta)
 = T+2 - 2g,
 \label{eq:Hurwitz-inequality}
\end{equation}
where $c_{\Omega}(\pi)$ denotes the number of cycles of $\pi$ as a permutation of $\Omega$, including $1$-cycles, and $g$ is the genus of the orientable surface associated with the transitive pair of permutations \((\alpha|_\Omega,\beta|_\Omega)\) For a permutation $\pi$ of $\Omega$, the branching number can be defined as\footnote{This agrees with the branching number defined in (\ref{eq:Branchnumdef}). Recall that adjoining fixed points does not change the branching number. Each additional fixed point increases
both $T$ and $c_{\Omega}(\pi)$ by one. In the end, all fixed points in (\ref{eq:B-Omega}) cancel out. For example, for $\alpha$, we have
\[
c_{\Omega}(\alpha)=1+(T-p),
\]
and therefore
\begin{equation}
 B_{\Omega}(\alpha)
 =T-\bigl(1+T-p\bigr)
 =p-1
 =B(\alpha).
\end{equation}}.
\begin{equation}
 B_{\Omega}(\pi)=T-c_{\Omega}(\pi).
 \label{eq:B-Omega}
\end{equation}
The branching number for $\beta$ (which has exactly $r$ cycles on $\Omega$), and $\alpha\beta$, are
\begin{equation}
 B_{\Omega}(\beta)=T-r , \qquad B_{\Omega}(\alpha\beta)
   =T-c_{\Omega}(\alpha\beta).
\end{equation}
Using \eqref{eq:B-Omega}, the formula \eqref{eq:Hurwitz-inequality} becomes
\begin{align}
B_{\Omega}(\alpha)
+B_{\Omega}(\beta)
+B_{\Omega}(\alpha\beta)
&= 2(T-1) + 2g.
\label{eq:Hurwitz-B}
\end{align}
\vspace{5pt}
\hrule
\vspace{5pt}
\textbf{Example:}
Consider
\bea
	\alpha &=& (12354)(6)(7)(8)(9) , \qquad \beta = (167)(384)(59)(2). 
\eea
Then
\bea
	  d_1 &=& \{ 1,2,3,4,5 \}, \qquad	 \Omega = \{ 1,2,3,4,5,6,7,8,9 \},\\
	  c_{\Omega}(\alpha) &=& 5, \qquad c_{\Omega}(\beta) = 4, \qquad T = 9.
\eea
We find that $\alpha \beta = \gamma = (128467)(395)$ with $c_{\Omega}(\alpha\beta) = 2$. Thus, 
\bea
	c_{\Omega}(\alpha) + c_{\Omega}(\beta) + c_{\Omega}(\alpha \beta) = 11, \qquad T+2 = 11, \qquad g = 0.
\eea 
The branching numbers are
\bea
	B(\alpha) = 9 - 5 = 4, \qquad B(\beta) = 9 - 4 = 5, \qquad B(\gamma) = 7.
\eea
Then,
\bea
	B(\alpha) + B(\beta) + B(\alpha \beta)  = 16, \qquad 2(T-1) = 16.
\eea
\vspace{5pt}
\hrule
\vspace{5pt}
We now apply this inequality to the product $C_{(p)} \cdot C_{\tau}$. Recall our formula for the branching number in terms of $m$
\bea
\label{eq:RecallBformulaitom}
B(\alpha\beta) = B(\alpha)+B(\beta) - 2m
\eea
The cycles of $\beta$ not contained in $\Omega$ are untouched by
$\alpha$ and therefore make the same contribution to the branching
number of $\beta$ and $\alpha\beta$. Thus, (\ref{eq:RecallBformulaitom}) may be computed entirely on $\Omega$. Hence
\begin{equation}
B_{\Omega}(\alpha\beta)
=
B_{\Omega}(\alpha)+B_{\Omega}(\beta)-2m.
\label{eq:B-product-Omega}
\end{equation}
Substituting this into \eqref{eq:Hurwitz-B} gives
\begin{equation}
2B_{\Omega}(\alpha)+2B_{\Omega}(\beta)-2m
= 2(T-1) + 2g.
\end{equation}
Using
\[
B_{\Omega}(\alpha)=p-1,
\qquad
B_{\Omega}(\beta)=T-r,
\]
we obtain
\begin{align}
2(p-1)+2(T-r)-2m
&= 2(T-1) + 2g,
\\
m&= p-r-g.
\label{eq:m-pr}
\end{align}
Recall that $r$ was the number of cycles of $\beta$ touched by $\alpha$. By definition, $L$ is the minimum number of cycles of $\beta$ required to accommodate all $p$ points of $d_1$. Thus, $r \geq L$, and
\bea
\label{eq:pmrbeqm}
	m&\leq p-L - g.
\eea
Since genus $g \geq 0$, we have $m \leq p -r$, and also $m \leq p-L$.

\subsection{Second inequality }\label{Secondineq}

With $\gamma = \alpha\beta$, for any $p$-cycle $\alpha$ and any $\beta$, begin again from 
\bea
	B(\gamma)_{\Omega} &=& B(\alpha)_{\Omega} + B(\beta)_{\Omega} - 2m,\nnm\\
	T - c_{\Omega}(\gamma) &=& (p-1) + (T-r) - 2m,\nnm\\
\label{eq:cOgammaeq}
	c_{\Omega}(\gamma) &=& 2m - (p-r) + 1
\eea
Using (\ref{eq:m-pr}), 
\bea
\label{eq:exactcpmega}
	c_{\Omega}(\gamma) = m + 1 - g.
\eea
Recall that the number of fixed points generated in $\alpha \beta$ is $k$, and that $c_{\Omega}(\gamma)$ is the number of cycles of $\gamma|_{\Omega}$ including fixed points. Thus, $k$ can never be greater than $c_{\Omega}(\gamma)$. We therefore have $k \leq c_{\Omega}(\gamma) = m + 1 - g$. In fact, if we denote by $\ell_{\Omega}(\gamma)$ the number of non-trivial cycles of $\gamma|_{\Omega}$, then $c_{\Omega}(\gamma) = k + \ell_{\Omega}(\gamma)$, and (\ref{eq:exactcpmega}) becomes 
\begin{equation}
\label{eq:GenFPmellgammag}
\boxed{k = m+1 - \ell_{\Omega}(\gamma) - g.}
\end{equation}
Then going back to $k \leq  m + 1 - g$, we obtain
\bea
\label{eq:thirdineq}
	k \leq m + 1.
\eea
\begin{enumerate}
\vspace{5pt}
\hrule
\vspace{5pt}
  \item \textbf{Example:} Consider a 7-cycle permutation $\alpha$, and permutation $\beta$ having cycle type $(7,2,2)$
\bea
	\alpha = (1,2,3,4,5,6,7), \quad \beta = (1,5,4,10,8,11,2)(12,17)(15,18),
\eea
where we have suppressed the fixed points but still should be counted. We have $B_{max} = B(\alpha) + B(\beta) = 14$. Here $r = 4$, since $\alpha$ touches cycles
\bea
	(1,5,4,10,8,11,2), \qquad (3), \qquad (6), \qquad (7).
\eea  
Next, 
$$\Omega = \{ 1 ,2,3,4,5,6,7,8,10,11 \}, \qquad T = 10.$$
The product is
\bea
	\gamma &=& \alpha\beta = (2,3,10,8,11)(5,6,7)(12,17)(15,18) ,\\
	&&\hbox{1 and 4 are fixed points}, \qquad B(\gamma) = 8 \qquad \Rightarrow \qquad m = 3.
\eea
We have $k=2$, and $c_{\Omega}(\gamma) = 4$, with the four cycles of $\gamma$ restricted to $\Omega$ being 
\bea
	(1), \qquad (2,3,10,8,11), \qquad (4),  \qquad (5,6,7).
\eea
Thus, $c_{\Omega}(\gamma) \leq m+1$ is obeyed with equality in this example. We can verify that $p-r \geq m$ is obeyed also with equality. 
  \item\textbf{Example:} Consider a 7-cycle permutation $\alpha$, and permutation $\beta$ having cycle type $(7,2,2)$
\bea
	\alpha = (1,2,3,4,5,6,7), \quad \beta = \alpha^{-1}(8,9)(10,11),
\eea
We have $B_{max} = B(\alpha) + B(\beta) = 14$. Here $r = 1$, and 
$$\Omega = \{ 1 ,2,3,4,5,6,7 \}, \qquad T = 7.$$
The product is
\bea
	\gamma &=& \alpha\beta = (1)(2)\cdots (7)(8,9)(10,11) ,\\
	&&\hbox{ $\{ 1,2, \cdots , 7 \}$ are fixed points}, \qquad B(\gamma) = 2 \qquad \Rightarrow \qquad m = 6.
\eea
We have $k = c_{\Omega}(\gamma) = 7$. Thus, $c_{\Omega}(\gamma) \leq m+1$ is obeyed again with equality in this example. We can verify that $p-r \geq m$ is obeyed also with equality. 
\end{enumerate}
\vspace{5pt}
\hrule
\vspace{5pt}
If we have at least one non-trivial cycle in $\gamma|_{\Omega}$, then $k \leq c_{\Omega}(\gamma) - 1$, and it therefore follows that
\bea
\label{eq:kleqmA2app}
	k \leq m.
\eea
Note that in Example 1 above, $\gamma|_{\Omega}$ has two non-trivial cycles, while $\gamma|_{\Omega}$ in Example 2 contains zero non-trivial cycles. Thus, we have two inequalities:
\bea
	k &\leq& m+1 \qquad \hbox{ $\gamma|_{\Omega}$ could contain zero non-trivial cycles,} \nonumber\\
	k &\leq& m \qquad \hbox{ $\gamma|_{\Omega}$ contains at least one non-trivial cycle.} \nonumber
\eea
$\gamma|_{\Omega}$ contains zero non-trivial cycles if and only if every point in $\Omega$ is a fixed point of $\gamma$: $\gamma|_{\Omega} = \mathrm{Id}$. But this requires that $\beta|_{\Omega} = \alpha^{-1}$. It follows that, for this configuration,
\bea
	r &=& 1, \qquad T = p, \qquad c_{\Omega}(\gamma) = p,
\eea
and from (\ref{eq:cOgammaeq}), $m=p-1$. For this configuration, this value for $m$ is also $m_{max}$. To see this, recall that $m_{max} \leq \hbox{min}(B(\tau) , p-1)$. And since $\beta|_{\Omega} = \alpha^{-1}$, $\beta$ (with cycle type $\tau$) contains a $p$-cycle, and it follows that $B(\tau) \geq p-1$. 

We can now make the general statement: 
$$\gamma|_\Omega \text{ has zero non-trivial cycles} \iff m = p-1 \text{ \emph{and} } \beta \text{ contains a $p$-cycle equal to $\alpha^{-1}$}. $$
For all other configurations, $\gamma|_{\Omega}$ contains at least one non-trivial cycle, and consequently the tighter bound $k\leq m$ holds.




\subsection{Third inequality }\label{3rdineq}

Next, let
\bea
	d_1 = \hbox{supp}(\alpha), \qquad d_2 = \hbox{supp}(\beta),
\eea
again be the non-trivial supports of both $\alpha$ and $\beta$ respectively, where $|d_1| = p$. Permutations $\alpha$ and $\beta$ may also be regarded as permutations of the common set $d_1 \cup d_2$. Consider $d_1 \cup d_2$, with $s = |d_1 \cap d_2| > 0$. The cardinality of set $d_1 \setminus d_2$ is $p-s$. I.e., there are $p-s$ points in set $d_1$ that are not inside $d_2$. These points in $d_1 \setminus d_2$ must appear as 1-cycles in the full permutation $\beta$ on $d_1 \cup d_2$. Again let $r$ be the number of cycles of $\beta$ touched by $\alpha$. $\alpha$ must necessarily touch these $p-s$ 1-cycles of $\beta$, and at least one non-trivial cycle of $\beta$. Thus
\bea
	r \geq p-s +1.
\eea
Using this inequality in (\ref{eq:m-pr}), we have
\bea
	s \geq p - r + 1, \qquad \Rightarrow \qquad s \geq m+1+g.
\eea
We have therefore arrived at the following inequality:
\bea
\label{eq:Secineqhurwitz}
	|d_1 \cap d_2| \geq m + 1.
\eea
Recall that $2m$ was the loss of branching number between $B(\rho)$ and $B(\alpha) + B(\beta)$. Inequality (\ref{eq:Secineqhurwitz}) implies that in order for the branching number to decrease by $2m$, the supports must overlap in at least $m+1$ points. 

There is another nice consistency check we can perform. Combining (\ref{eq:Secineqhurwitz}) with (\ref{eq:thirdineq}), we recover (\ref{eq:Upperboundfork}) from Proposition \ref{ificedpointelementofintersection}.
\bea
	k \leq m+1 \leq |d_1 \cap d_2|
\eea
If $s = 1$, we must have $m = 0$. In the $m=0$ sector, we already know that $k=0$. Indeed, no fixed point can be generated if supports $d_1$ and $d_2$ share only one common point. The above inequalities are consistent with this, giving $k \leq 1$.

Above we excluded the case where $s=0$. If $ s = 0$, then all the points in $d_1$ must appear as 1-cycles in $\beta$ and $\alpha$ touches all of these $p$ 1-cycles and nothing else of $\beta$. Thus, $r = p$. Then, it follows from (\ref{eq:m-pr}) that $m = 0$, and consequently that $k=0$. 


\section{Further discussion of Proposition \ref{Proptauigeqp} using FH}\label{AltproofforPropProptauigeqp}

We can also use the Farahat-Higman formula (\ref{eq:FHformuladeg})
to determine $|\rho|$. In the configuration considered
in Proposition \ref{Proptauigeqp}, the support of $\alpha$ is entirely
contained within the support of the $\tau_i$-cycle
of $\beta$:
\[
    d_1 \subset d_2^{(i)} \subseteq d_2,
    \qquad
    d_2^{(i)} = \{i_1,\ldots,i_{\tau_i}\}.
\]
Consequently,
\[
    d_1 \cup d_2 = d_2,
    \qquad
    |d_1 \cup d_2| = |\tau|.
\]
In Proposition \ref{Proptauigeqp} we established that the maximum
number of generated fixed points is $p-1$, and that
this configuration attains this maximum. It follows
from the FH formula (\ref{eq:FHformuladeg}) that
\[
    d^\rho_{(p),\tau}
    = |\tau|-|\rho| = p-1.
\]
Solving for $|\rho|$, we obtain
\begin{equation}
    |\rho| = |\tau|-(p-1)
    = \tau_i-p+1+\sum_{j\neq i}\tau_j,
\end{equation}
which is consistent with the cycle type obtained
in equation (\ref{eq:cyclerhotaubigpnoparteqp}).

\section{Proof of statement (\ref{eq:singlecycleoflengthtauLminusPmL})}\label{Proofofsinglecyclestatement}

Let us only consider the cycles in $\tau$ that participate in the multiplication $\alpha\beta$. Thus, we only consider the support of $d_2$ restricted to the subsets $\tau_I, I\in \cL$. The remaining support and cycles of $\beta$ remain untouched. Support $d_1$ is contained inside $L$ subsets of $d_2$, and since all $\tau_i < p$, we need $L\geq 2$. To minimise $L$, let $d_1$ be fully distributed over the first $L$ subsets of $d_2$. We can choose a configuration for which
\bea
	d_1 &=& \{i^{(1)}_1, \ldots, i^{(1)}_{x_1}, \; i^{(2)}_1, \ldots, i^{(2)}_{x_2}, \; \ldots, \; i^{(L)}_1, \ldots, i^{(L)}_{x_L}\}, \qquad \sum^{L}_{I=1}x_I = p \\
	d_2\big|_{\mathcal{L}} &=& \bigsqcup\limits_{I \in \cL} d^{(I)}_{2} = \bigsqcup\limits^{L}_{I = 1} d^{(I)}_{2},\\
	d^{(I)}_2 &=& \{ i^{(I)}_1 , \cdots , i^{(I)}_{x_I} , j^{(I)}_{1} , \cdots , j^{(I)}_{y_I} \}, \qquad I \in \cL, \qquad I = 1,2,\cdots , L, \qquad x_I + y_I = \tau_I.
	\nonumber 	
\eea
Thus,
\bea
	|d_1 \cap d^{(I)}_{2}| = | i^{(I)}_{1} , \cdots , i^{(I)}_{x_I} | = x_I
\eea
In the intersection $d_1 \cap d^{(I)}_{2}$ choose as fixed points:
\bea
\label{eqFP}
	\hbox{fixed points in $d_1 \cap d^{(I)}_{2}$ } = \{ i^{(I)}_{1} , \cdots , i^{(I)}_{x_I -1}  \},
\eea
where we used Proposition \ref{Propdd1intd2imaxnumfp}. We are also free to choose
\bea
	\alpha = ( i^{(1)}_{1} , \cdots , i^{(1)}_{x_1} , i^{(2)}_{1} , \cdots , i^{(2)}_{x_2} , \cdots , i^{(L)}_{1} , \cdots , i^{(L)}_{x_L} ).
\eea
With the form $\alpha$ chosen, and with the fixed points in (\ref{eqFP}), permutation $\beta$ must take the form
\bea
	\beta = (i^{(1)}_{1} \beta_{j^{(1)}} i^{(1)}_{x_1} \cdots i^{(1)}_{2}  )(i^{(2)}_{1} \beta_{j^{(2)}} i^{(2)}_{x_2} \cdots i^{(2)}_{2}  )\cdots (i^{(L)}_{1} \beta_{j^{(L)}} i^{(L)}_{x_L} \cdots  i^{(L)}_{2}  )
\eea
where $\beta_{j^{(I)}}$ is the part of cycle $\beta_{I}$ containing the $j^{(I)}_{k}$'s in any order. For $x_I=1$, the string
$i_{x_I}^{(I)},\ldots,i_2^{(I)}$ is understood to
be empty. Similarly, for $y_I=0$, the string
$\beta_j^{(I)}$ is empty. Then, $\alpha\beta$ has the following action on the non-fixed points. Starting from $i^{(1)}_{x_1}$,
\bea
	\alpha\beta: i^{(1)}_{x_1} \mapsto j^{(2)}_{1} \mapsto \cdots \mapsto j^{(2)}_{y_2} \mapsto i^{(2)}_{x_2} \mapsto j^{(3)}_{1} \mapsto \cdots \mapsto j^{(3)}_{y_3} \mapsto i^{(3)}_{x_3} \mapsto \cdots \mapsto i^{(L)}_{x_L} \mapsto j^{(1)}_{1} \mapsto \cdots \mapsto i^{(1)}_{x_1} . \nonumber
\eea
Each of the remaining non-fixed points appears exactly once in this chain. Thus, $\alpha\beta$ is a single cycle. What is the length of this cycle? How many points in total are shifted?
\bea
	(\tau_1 - x_1 + 1) + (\tau_2 - x_2 + 1) + \cdots + (\tau_L - x_L + 1) = \sum_{i}\tau_i - p + L.
\eea
\textbf{Using FH to obtain $\sum_{i}\tau_i - p + L$:} We can also obtain the length of this single cycle by applying the FH formula (\ref{eq:FHformuladeg}). The degree we use is $p-L$, and since all of $d_1$ is distributed over the $L$ subsets of $\tau_{I}$, we have
\bea
	\big|d_1 \cup d_2|_{\mathcal{L}} \big| = \sum_{I\in \cL} \tau_I .
\eea
The Farahat-Higman formula (\ref{eq:FHformuladeg}) then gives\footnote{In this calculation, both $\rho$ and $\tau$ refer
only to the participating parts of the corresponding
cycle types.}
\bea
	p-L &=&  \sum_{I\in \cL}\tau_I - |\rho|.
\eea
Solving for the length of $|\rho|$, we find
\bea
\label{eqFHformforlengthofrho}
	    |\rho| =  \sum_{I\in \cL}\tau_I - (p-L).
\eea
We then follow all of the steps proceeding from statement (\ref{eq:singlecycleoflengthtauLminusPmL}) to arrive at cycle type in (\ref{eq:cycletyperhoLtauilesspalli}) and branching number in (\ref{eq:BranchingnumberGeneral2}).

\textbf{Consistency check:} The following argument is not used to establish (\ref{eq:singlecycleoflengthtauLminusPmL}). Having already proved directly above that the participating part of $\alpha\beta$ is a single cycle, we can verify that the Farahat–Higman formula (\ref{eq:FHformuladeg}), together with the branching number (\ref{eq:BranchingnumberGeneral2}) reproduces $\ell(\rho)=1$. Assume the branching number is given by (\ref{eq:BranchingnumberGeneral2}). Substituting $|\rho| = B(\rho) + \ell(\rho)$ into (\ref{eqFHformforlengthofrho}),
\bea
	B(\rho) + \ell(\rho) &=& \sum_{I\in \cL}\tau_I - (p-L),\\
	(p-1) + B(\tau) - 2(p-L) + \ell(\rho) &=& \sum_{I\in \cL}\tau_I - (p-L),\\
	(p-1) + |\tau| - \ell(\tau) - 2(p-L)+ \ell(\rho)  &=& \sum_{I\in \cL}\tau_I - (p-L),\\
	(p-1) + \sum_{I\in \cL}\tau_I - L - 2(p-L) + \ell(\rho) &=& \sum_{I\in \cL}\tau_I - (p-L),\\
	\sum_{I\in \cL}\tau_I - (p - L) - 1 + \ell(\rho) &=& \sum_{I\in \cL}\tau_I - (p-L),\\
	\ell(\rho) &=& 1.
\eea
This was only the part of $\rho$ resulting from $\alpha$ interacting with the cycles $\tau_I , I \in \cL$ only. If we considered the full cycle type of $\tau$, we would have obtained
\bea
	|\rho| &=& \sum_{I \in \left[ \ell(\tau) \right] \setminus \cL } \tau_I + \left( \sum_{I\in \cL}\tau_I  - (p-L)\right),\\
	\ell(\rho) &=& \ell(\tau) - (L-1). 
\eea

\section{Explicit low degree formulas}\label{lowdegcomputations}

\subsection{$C^{2}_{(p)}$ for $p=2,3, \cdots ,9 $}\label{lowdegcomputationsD1}

For $C^{2}_{(p)}$, we even know the structure constants of the single-cycle class sums. 
\bea
	&&\hbox{sector $m<p-1$} \qquad (m)!\big[ 2(p-m)-1 \big]\binom{n - 2 (p-m) +1 }{ m } C_{2(p-m)-1} \nnm\\
	&&\hspace{120pt} + \hbox{lower-degree terms}.\\
	&& \hbox{sector $m = p-1$}\qquad (p-1)!\binom{n}{p}C_{\emptyset}.
\eea
\bea
	C_{(2)}C_{(2)} &=& 3 C_{(3)} +2 C_{(22)} + \binom{n}{2}C_{\emptyset} .\\
	C_{(3)}C_{(3)} &=& 5 C_{(5)} +2 C_{(33)} + 8C_{(22)} + \left[3\binom{n-3}{1} + 1\right] C_{3} + 2 \binom{n}{3}C_{\emptyset} .\\
	C_{(4)}C_{(4)} &=& 7 C_{(7)} + 2 C_{(44)} +16 C_{(42)} + 27 C_{(33)} + 15C_{(5)} +  5 \binom{n-5}{1}C_{(5)} \nonumber \\&& + 3\binom{n-3}{1}C_{(3)} + 6\binom{n-3}{2}C_{(3)} + 2 C_{(22)} + 16 \binom{n-4}{1}C_{(22)} + 6 \binom{n}{4}C_{\emptyset}. \nnm\\
\eea
\[
\begin{aligned}
C_{(5)}C_{(5)} \;=\;&
\left[
2\,C_{(5,5)}
+9\,C_{(9)}
\right]_{B=8}
\\[1mm]
&+\left[
64\,C_{(4,4)}
+45\,C_{(5,3)}
+24\,C_{(6,2)}
+\Bigl(84+7\binom{n-7}{1}\Bigr)C_{(7)}
\right]_{B=6}
\\[1mm]
&+\left[
96\,C_{(3,2,2)}
+\Bigl(54+54\binom{n-6}{1}\Bigr)C_{(3,3)}
+\Bigl(64+32\binom{n-6}{1}\Bigr)C_{(4,2)}
\right.\\
&\hspace{1.5cm}\left.
+\Bigl(8+45\binom{n-5}{1}+10\binom{n-5}{2}\Bigr)C_{(5)}
\right]_{B=4}
\\[1mm]
&+\left[
\Bigl(8\binom{n-4}{1}+48\binom{n-4}{2}\Bigr)C_{(2,2)}
+\Bigl(12\binom{n-3}{2}+18\binom{n-3}{3}\Bigr)C_{(3)}
\right]_{B=2}
\\[1mm]
&+\left[
24\binom{n}{5}\,C_{\varnothing}
\right]_{B=0}.
\end{aligned}
\]
\[
\begin{aligned}
C_{(6)}C_{(6)} \;=\;&
\left[
2\,C_{(6,6)}
+11\,C_{(11)}
\right]_{B=10}
\\[1mm]
&+\left[
125\,C_{(5,5)}
+96\,C_{(6,4)}
+63\,C_{(7,3)}
+32\,C_{(8,2)}
+\bigl(300+9\binom{n-9}{1}\bigr)C_{(9)}
\right]_{B=8}
\\[1mm]
&+\left[
378\,C_{(3,3,3)}
+288\,C_{(4,3,2)}
+160\,C_{(5,2,2)}
+\bigl(464+128\binom{n-8}{1}\bigr)C_{(4,4)}
\right.\\
&\hspace{1.5cm}\left.
+\bigl(510+90\binom{n-8}{1}\bigr)C_{(5,3)}
+\bigl(486+48\binom{n-8}{1}\bigr)C_{(6,2)}\right.\\
&\hspace{1.5cm}\left.
+\bigl(280+252\binom{n-7}{1}+14\binom{n-7}{2}\bigr)C_{(7)}
\right]_{B=6}
\\[1mm]
&+\left[
576\,C_{(2,2,2,2)}
+\bigl(312+288\binom{n-7}{1}\bigr)C_{(3,2,2)}
\right.\\
&\hspace{1.5cm}\left.
+\bigl(36+216\binom{n-6}{1}+162\binom{n-6}{2}\bigr)C_{(3,3)}
+\bigl(32+256\binom{n-6}{1}+96\binom{n-6}{2}\bigr)C_{(4,2)}
\right.\\
&\hspace{1.5cm}\left.
+\bigl(40\binom{n-5}{1}+180\binom{n-5}{2}+30\binom{n-5}{3}\bigr)C_{(5)}
\right]_{B=4}
\\[1mm]
&+\left[
\bigl(40\binom{n-4}{2}+192\binom{n-4}{3}\bigr)C_{(2,2)}
+\bigl(60\binom{n-3}{3}+72\binom{n-3}{4}\bigr)C_{(3)}
\right]_{B=2}
\\[1mm]
&+\left[
120\binom{n}{6}\,C_{\varnothing}
\right]_{B=0}.
\end{aligned}
\]

\[
\begin{aligned}
C_{(7)}C_{(7)} \;=\;&
\left[
2\,C_{(7,7)}
+13\,C_{(13)}
\right]_{B=12}
\\[1mm]
&+\left[
216\,C_{(6,6)}
+175\,C_{(7,5)}
+128\,C_{(8,4)}
+81\,C_{(9,3)}
+40\,C_{(10,2)}
+\bigl(825+11\binom{n-11}{1}\bigr)C_{(11)}
\right]_{B=10}
\\[1mm]
&+\left[
960\,C_{(4,4,3)}
+810\,C_{(5,3,3)}
+640\,C_{(5,4,2)}
+432\,C_{(6,3,2)}
+224\,C_{(7,2,2)}
\right.\\
&\hspace{1.5cm}\left.
+\bigl(2350+250\binom{n-10}{1}\bigr)C_{(5,5)}
+\bigl(2496+192\binom{n-10}{1}\bigr)C_{(6,4)}
\right.\\
&\hspace{1.5cm}\left.
+\bigl(2541+126\binom{n-10}{1}\bigr)C_{(7,3)}
+\bigl(2048+64\binom{n-10}{1}\bigr)C_{(8,2)}
\right.\\
&\hspace{1.5cm}\left.
+\bigl(3240+900\binom{n-9}{1}+18\binom{n-9}{2}\bigr)C_{(9)}
\right]_{B=8}
\\[1mm]
&+\left[
2160\,C_{(3,3,2,2)}
+1536\,C_{(4,2,2,2)}
+\bigl(3564+1134\binom{n-9}{1}\bigr)C_{(3,3,3)}
\right.\\
&\hspace{1.5cm}\left.
+\bigl(3360+864\binom{n-9}{1}\bigr)C_{(4,3,2)}
+\bigl(3400+480\binom{n-9}{1}\bigr)C_{(5,2,2)}
\right.\\
&\hspace{1.5cm}\left.
+\bigl(1664+1856\binom{n-8}{1}+384\binom{n-8}{2}\bigr)C_{(4,4)}
\right.\\
&\hspace{1.5cm}\left.
+\bigl(1620+2040\binom{n-8}{1}+270\binom{n-8}{2}\bigr)C_{(5,3)}
\right.\\
&\hspace{1.5cm}\left.
+\bigl(1728+1944\binom{n-8}{1}+144\binom{n-8}{2}\bigr)C_{(6,2)}
\right.\\
&\hspace{1.5cm}\left.
+\bigl(180+1400\binom{n-7}{1}+1008\binom{n-7}{2}+42\binom{n-7}{3}\bigr)C_{(7)}
\right]_{B=6}
\\[1mm]
&+\left[
\bigl(1920+2304\binom{n-8}{1}\bigr)C_{(2,2,2,2)}
+\bigl(168+1560\binom{n-7}{1}+1152\binom{n-7}{2}\bigr)C_{(3,2,2)}
\right.\\
&\hspace{1.5cm}\left.
+\bigl(216\binom{n-6}{1}+1080\binom{n-6}{2}+648\binom{n-6}{3}\bigr)C_{(3,3)}
\right.\\
&\hspace{1.5cm}\left.
+\bigl(192\binom{n-6}{1}+1280\binom{n-6}{2}+384\binom{n-6}{3}\bigr)C_{(4,2)}
\right.\\
&\hspace{1.5cm}\left.
+\bigl(240\binom{n-5}{2}+900\binom{n-5}{3}+120\binom{n-5}{4}\bigr)C_{(5)}
\right]_{B=4}
\\[1mm]
&+\left[
\bigl(240\binom{n-4}{3}+960\binom{n-4}{4}\bigr)C_{(2,2)}
+\bigl(360\binom{n-3}{4}+360\binom{n-3}{5}\bigr)C_{(3)}
\right]_{B=2}
\\[1mm]
&+\left[
720\binom{n}{7}\,C_{\varnothing}
\right]_{B=0}.
\end{aligned}
\]

{\small
\allowdisplaybreaks
\begin{align*}
C^2_{(8)}={}&
\Bigg[
2\,C_{(8,8)}
+15\,C_{(15)}
\Bigg]_{B=14}
\\[1mm]
&+\Bigg[
343\,C_{(7,7)}
+288\,C_{(8,6)}
+225\,C_{(9,5)}
+160\,C_{(10,4)}
\\
&\qquad
+99\,C_{(11,3)}
+48\,C_{(12,2)}
+\bigl(1911+13\binom{n-13}{1}\bigr)C_{(13)}
\Bigg]_{B=12}
\\[1mm]
&+\Bigg[
2240\,C_{(5,4,4)}
+1950\,C_{(5,5,3)}
+1728\,C_{(6,4,3)}
+1200\,C_{(6,5,2)}
\\
&\qquad
+1134\,C_{(7,3,3)}
+896\,C_{(7,4,2)}
+576\,C_{(8,3,2)}
+288\,C_{(9,2,2)}
\\
&\qquad
+\bigl(8694+432\binom{n-12}{1}\bigr)C_{(6,6)}
+\bigl(9065+350\binom{n-12}{1}\bigr)C_{(7,5)}
\\
&\qquad
+\bigl(9376+256\binom{n-12}{1}\bigr)C_{(8,4)}
+\bigl(8667+162\binom{n-12}{1}\bigr)C_{(9,3)}
\\
&\qquad
+\bigl(6250+80\binom{n-12}{1}\bigr)C_{(10,2)}
\\
&\qquad
+\bigl(21560+2475\binom{n-11}{1}
+22\binom{n-11}{2}\bigr)C_{(11)}
\Bigg]_{B=10}
\\[1mm]
&+\Bigg[
9234\,C_{(3,3,3,3)}
+6912\,C_{(4,3,3,2)}
+5376\,C_{(4,4,2,2)}
\\
&\qquad
+4320\,C_{(5,3,2,2)}
+2304\,C_{(6,2,2,2)}
\\
&\qquad
+\bigl(23232+2880\binom{n-11}{1}\bigr)C_{(4,4,3)}
\\
&\qquad
+\bigl(23220+2430\binom{n-11}{1}\bigr)C_{(5,3,3)}
\\
&\qquad
+\bigl(19680+1920\binom{n-11}{1}\bigr)C_{(5,4,2)}
\\
&\qquad
+\bigl(20520+1296\binom{n-11}{1}\bigr)C_{(6,3,2)}
\\
&\qquad
+\bigl(17528+672\binom{n-11}{1}\bigr)C_{(7,2,2)}
\\
&\qquad
+\bigl(25300+9400\binom{n-10}{1}
+750\binom{n-10}{2}\bigr)C_{(5,5)}
\\
&\qquad
+\bigl(25056+9984\binom{n-10}{1}
+576\binom{n-10}{2}\bigr)C_{(6,4)}
\\
&\qquad
+\bigl(25704+10164\binom{n-10}{1}
+378\binom{n-10}{2}\bigr)C_{(7,3)}
\\
&\qquad
+\bigl(25600+8192\binom{n-10}{1}
+192\binom{n-10}{2}\bigr)C_{(8,2)}
\\
&\qquad
+\bigl(11340+16200\binom{n-9}{1}
+3600\binom{n-9}{2}
+54\binom{n-9}{3}\bigr)C_{(9)}
\Bigg]_{B=8}
\\[1mm]
&+\Bigg[
16128\,C_{(3,2,2,2,2)}
\\
&\qquad
+\bigl(27000+8640\binom{n-10}{1}\bigr)C_{(3,3,2,2)}
\\
&\qquad
+\bigl(26880+6144\binom{n-10}{1}\bigr)C_{(4,2,2,2)}
\\
&\qquad
+\bigl(11016+17820\binom{n-9}{1}
+4536\binom{n-9}{2}\bigr)C_{(3,3,3)}
\\
&\qquad
+\bigl(11712+16800\binom{n-9}{1}
+3456\binom{n-9}{2}\bigr)C_{(4,3,2)}
\\
&\qquad
+\bigl(12120+17000\binom{n-9}{1}
+1920\binom{n-9}{2}\bigr)C_{(5,2,2)}
\\
&\qquad
+\bigl(1104+9984\binom{n-8}{1}
+9280\binom{n-8}{2}
+1536\binom{n-8}{3}\bigr)C_{(4,4)}
\\
&\qquad
+\bigl(1140+9720\binom{n-8}{1}
+10200\binom{n-8}{2}
+1080\binom{n-8}{3}\bigr)C_{(5,3)}
\\
&\qquad
+\bigl(1080+10368\binom{n-8}{1}
+9720\binom{n-8}{2}
+576\binom{n-8}{3}\bigr)C_{(6,2)}
\\
&\qquad
+\bigl(1260\binom{n-7}{1}
+8400\binom{n-7}{2}
+5040\binom{n-7}{3}
+168\binom{n-7}{4}\bigr)C_{(7)}
\Bigg]_{B=6}
\\[1mm]
&+\Bigg[
\bigl(1008+11520\binom{n-8}{1}
+11520\binom{n-8}{2}\bigr)C_{(2,2,2,2)}
\\
&\qquad
+\bigl(1176\binom{n-7}{1}
+9360\binom{n-7}{2}
+5760\binom{n-7}{3}\bigr)C_{(3,2,2)}
\\
&\qquad
+\bigl(1512\binom{n-6}{2}
+6480\binom{n-6}{3}
+3240\binom{n-6}{4}\bigr)C_{(3,3)}
\\
&\qquad
+\bigl(1344\binom{n-6}{2}
+7680\binom{n-6}{3}
+1920\binom{n-6}{4}\bigr)C_{(4,2)}
\\
&\qquad
+\bigl(1680\binom{n-5}{3}
+5400\binom{n-5}{4}
+600\binom{n-5}{5}\bigr)C_{(5)}
\Bigg]_{B=4}
\\[1mm]
&+\Bigg[
\bigl(1680\binom{n-4}{4}
+5760\binom{n-4}{5}\bigr)C_{(2,2)}
\\
&\qquad
+\bigl(2520\binom{n-3}{5}
+2160\binom{n-3}{6}\bigr)C_{(3)}
\Bigg]_{B=2}
\\[1mm]
&+\Bigg[
5040\binom{n}{8}\,C_{\varnothing}
\Bigg]_{B=0}.
\end{align*}
}

\begin{table}[htp]
\centering
\renewcommand{\arraystretch}{1.2}
\setlength{\tabcolsep}{8pt}
\begin{tabular}{|c|c|}
\hline
\textbf{Power of $n$} & \textbf{$B(\rho)$ appearing} \\
\hline
$0$ & $6,\;8,\;10,\;12$ \\
\hline
$1$ & $4,\;6,\;8,\;10$ \\
\hline
$2$ & $4,\;6,\;8$ \\
\hline
$3$ & $4,\;6$ \\
\hline
$4$ & $2,\;4$ \\
\hline
$5$ & $2$ \\
\hline
$7$ & $0$ \\
\hline
\end{tabular}
\caption{Powers of $n$ and the corresponding branching-number sectors
appearing in $C_{(7)}C_{(7)}$.}
\label{tab:C7C7}
\end{table}

\paragraph{Testing algorithm: $C^{2}_{(7)}$.}

To test our algorithm, we study $C^{2}_{(7)}$ and list only branching number, degree and cycle types.

\begin{align*}
C_{(7)}C_{(7)}:
\end{align*}

\noindent
\textbf{$B(\rho)=12$:}
\begin{align*}
n^0:\quad
&\rho\in
\bigl\{
(7,7),\,
(13)
\bigr\}.
\end{align*}

\noindent
\textbf{$B(\rho)=10$:}
\begin{align*}
n^1:\quad
&\rho\in
\bigl\{
(11)
\bigr\},
\\[1mm]
n^0:\quad
&\rho\in
\bigl\{
(6,6),\,
(7,5),\,
(8,4),\,
(9,3),\,
(10,2)
\bigr\}.
\end{align*}

\noindent
\textbf{$B(\rho)=8$:}
\begin{align*}
n^2:\quad
&\rho\in
\bigl\{
(9)
\bigr\},
\\[1mm]
n^1:\quad
&\rho\in
\bigl\{
(5,5),\,
(6,4),\,
(7,3),\,
(8,2)
\bigr\},
\\[1mm]
n^0:\quad
&\rho\in
\bigl\{
(4,4,3),\,
(5,3,3),\,
(5,4,2),\,
(6,3,2),\,
(7,2,2)
\bigr\}.
\end{align*}

\noindent
\textbf{$B(\rho)=6$:}
\begin{align*}
n^3:\quad
&\rho\in
\bigl\{
(7)
\bigr\},
\\[1mm]
n^2:\quad
&\rho\in
\bigl\{
(4,4),\,
(5,3),\,
(6,2)
\bigr\},
\\[1mm]
n^1:\quad
&\rho\in
\bigl\{
(3,3,3),\,
(4,3,2),\,
(5,2,2)
\bigr\},
\\[1mm]
n^0:\quad
&\rho\in
\bigl\{
(3,3,2,2),\,(4,2,2,2)
\bigr\}.
\end{align*}

\noindent
\textbf{$B(\rho)=4$:}
\begin{align*}
n^4:\quad
&\rho\in
\bigl\{
(5)
\bigr\},
\\[1mm]
n^3:\quad
&\rho\in
\bigl\{
(3,3),\,
(4,2)
\bigr\},
\\[1mm]
n^2:\quad
&\rho\in
\bigl\{
(3,2,2)
\bigr\},
\\[1mm]
n^1:\quad
&\rho\in
\bigl\{
(2,2,2,2)
\bigr\},
\\[1mm]
n^0:\quad
& \hbox{no new cycle types appear.}
\end{align*}

\noindent
\textbf{$B(\rho)=2$:}
\begin{align*}
n^5:\quad
&\rho\in
\bigl\{
(3)
\bigr\},
\\[1mm]
n^4:\quad
&\rho\in
\bigl\{
(2,2)
\bigr\},
\\[1mm]
n^3:\quad
&
\hbox{no new cycle types appear.}
\end{align*}

\noindent
\textbf{$B(\rho)=0$:}
\begin{align*}
n^7:\quad
&\rho=\emptyset.
\end{align*}

\paragraph{Testing algorithm: $C^{2}_{(8)}$.}

We present our computation for $C_{(8)}C_{(8)}$.

\begin{align*}
C_{(8)}C_{(8)}:
\end{align*}

\noindent
\textbf{$B(\rho)=14$:}
\begin{align*}
n^0:\quad
&\rho\in
\bigl\{
(15) , (8,8) \bigr\}
\end{align*}

\noindent
\textbf{$B(\rho)=12$:}
\begin{align*}
n^1:\quad
&\rho\in
\bigl\{
(13)
\bigr\},
\\[1mm]
n^0:\quad
&\rho\in
\bigl\{
(7,7),\,
(8,6),\,
(9,5),\,
(10,4),\,(11,3),\,
(12,2)
\bigr\},
\end{align*}

\noindent
\textbf{$B(\rho)=10$:}
\begin{align*}
n^2:\quad
&\rho\in
\bigl\{
(11)
\bigr\},
\\[1mm]
n^1:\quad
&\rho\in
\bigl\{
(6,6),\,
(7,5),\,
(8,4),\,(9,3) ,\,(10,2)
\bigr\},
\\[1mm]
n^0:\quad
&\rho\in
\bigl\{
(5,4,4),\,
(5,5,3),\,
(6,4,3),\,(6,5,2),\,(7,3,3),\\
&(7,4,2),\,(8,3,2),\,(9,2,2)\bigr\}
\end{align*}

\noindent
\textbf{$B(\rho)=8$:}
\begin{align*}
n^3:\quad
&\rho\in
\bigl\{
(9)
\bigr\},
\\[1mm]
n^2:\quad
&\rho\in
\bigl\{
(5,5),\,
(6,4),\,(7,3),\,(8,2)
\bigr\},
\\[1mm]
n^1:\quad
&\rho\in
\bigl\{
(4,4,3),\,(5,3,3),\,(5,4,2),\,(6,3,2),\,(7,2,2)
\bigr\},
\\[1mm]
n^0:\quad
&\rho\in
\bigl\{
(3,3,3,3),\,(4,3,3,2),\,(4,4,2,2),\,(5,3,2,2),\,(6,2,2,2)
\bigr\}
\end{align*}

\noindent
\textbf{$B(\rho)=6$:}
\begin{align*}
n^4:\quad
&\rho\in
\bigl\{
(7)
\bigr\},
\\[1mm]
n^3:\quad
&\rho\in
\bigl\{
(4,4),\,(5,3),\,(6,2)
\bigr\},
\\[1mm]
n^2:\quad
&\rho\in
\bigl\{
(3,3,3),\,(4,3,2),\,(5,2,2)
\bigr\},
\\[1mm]
n^1:\quad
&\rho\in
\bigl\{
(3,3,2,2),\,(4,2,2,2) \bigr\},
\\[1mm]
n^0:\quad
&\rho\in
\bigl\{
(3,2,2,2,2) \bigr\}
\end{align*}

\noindent
\textbf{$B(\rho)=4$:}
\begin{align*}
n^5:\quad
&\rho\in
\bigl\{
(5)
\bigr\},
\\[1mm]
n^4:\quad
&\rho\in
\bigl\{
(3,3),\,(4,2)\bigr\},
\\[1mm]
n^3:\quad
&\rho\in
\bigl\{
(3,2,2)\bigr\},
\\[1mm]
n^2:\quad
&\rho\in
\bigl\{
(2,2,2,2) \bigr\},
\\[1mm]
n^1:\quad
& \hbox{no new cycle types}
\\[1mm]
n^0:\quad
& \hbox{no new cycle types}
\end{align*}

\noindent
\textbf{$B(\rho)=2$:}
\begin{align*}
n^6:\quad
&\rho\in
\bigl\{
(3)
\bigr\},
\\[1mm]
n^5:\quad
&\rho\in
\bigl\{
(2,2)\},
\\[1mm]
n^4:\quad
&\hbox{no new cycle types }
\\[1mm]
n^3:\quad
& \hbox{no new cycle types}
\\[1mm]
n^2:\quad
& \hbox{no new cycle types}
\\[1mm]
n^1:\quad
& \hbox{no new cycle types}
\\[1mm]
n^0:\quad
& \hbox{no new cycle types}
\end{align*}

\noindent
\textbf{$B(\rho)=0$:}
\begin{align*}
n^8:\quad
&\rho=\emptyset.
\end{align*}

\paragraph{Testing algorithm: $C^{2}_{(9)}$.}

Lastly, we present our computation for $C_{(9)}C_{(9)}$.

\begin{align*}
C_{(9)}C_{(9)}:
\end{align*}

\noindent
\textbf{$B(\rho)=16$:}
\begin{align*}
n^0:\quad
&\rho\in
\bigl\{
(9,9),\,
(17)
\bigr\}.
\end{align*}

\noindent
\textbf{$B(\rho)=14$:}
\begin{align*}
n^1:\quad
&\rho\in
\bigl\{
(15)
\bigr\},
\\[1mm]
n^0:\quad
&\rho\in
\bigl\{
(8,8),\,
(9,7),\,
(10,6),\,
(11,5),\,
(12,4),\,(13,3),\,(14,2)
\bigr\}.
\end{align*}

\noindent
\textbf{$B(\rho)=12$:}
\begin{align*}
n^2:\quad
&\rho\in
\bigl\{
(13)
\bigr\},
\\[1mm]
n^1:\quad
&\rho\in
\bigl\{
(7,7),\,
(8,6),\,
(9,5),\,
(10,4),\,(11,3),\,
(12,2)
\bigr\},
\\[1mm]
n^0:\quad
&\rho\in
\bigl\{
(5,5,5),\,
(6,5,4),\,
(6,6,3),\,
(7,4,4),\,
(7,5,3),\,(7,6,2),\\
&(8,4,3),\,(8,5,2),\,(9,3,3),\,(9,4,2)\,(10,3,2),\,(11,2,2)
\bigr\}.
\end{align*}

\noindent
\textbf{$B(\rho)=10$:}
\begin{align*}
n^3:\quad
&\rho\in
\bigl\{
(11)
\bigr\},
\\[1mm]
n^2:\quad
&\rho\in
\bigl\{
(6,6),\,
(7,5),\,
(8,4),\,(9,3) ,\,(10,2)
\bigr\},
\\[1mm]
n^1:\quad
&\rho\in
\bigl\{
(5,4,4),\,
(5,5,3),\,
(6,4,3),\,(6,5,2),\,(7,3,3),\\
&(7,4,2),\,(8,3,2),\,(9,2,2)\bigr\},
\\[1mm]
n^0:\quad
&\rho\in
\bigl\{
(4,4,3,3),\,(4,4,4,2),\,(5,3,3,3),\,(5,4,3,2),\,(5,5,2,2),\,(6,3,3,2)\\
& (6,4,2,2),\,(7,3,2,2) , \, (8,2,2,2)\bigr\}.
\end{align*}

\noindent
\textbf{$B(\rho)=8$:}
\begin{align*}
n^4:\quad
&\rho\in
\bigl\{
(9)
\bigr\},
\\[1mm]
n^3:\quad
&\rho\in
\bigl\{
(5,5),\,
(6,4),\,(7,3),\,(8,2)
\bigr\},
\\[1mm]
n^2:\quad
&\rho\in
\bigl\{
(4,4,3),\,(5,3,3),\,(5,4,2),\,(6,3,2),\,(7,2,2)
\bigr\},
\\[1mm]
n^1:\quad
&\rho\in
\bigl\{
(3,3,3,3),\,(4,3,3,2),\,(4,4,2,2),\,(5,3,2,2),\,(6,2,2,2)
\bigr\},
\\[1mm]
n^0:\quad
& \rho\in
\bigl\{
(3,3,3,2,2),\,(4,3,2,2,2),\,(5,2,2,2,2) \bigr\},
\end{align*}

\noindent
\textbf{$B(\rho)=6$:}
\begin{align*}
n^5:\quad
&\rho\in
\bigl\{
(7)
\bigr\},
\\[1mm]
n^4:\quad
&\rho\in
\bigl\{
(4,4),\,(5,3),\,(6,2)
\bigr\},
\\[1mm]
n^3:\quad
&\rho\in
\bigl\{
(3,3,3),\,(4,3,2),\,(5,2,2)
\bigr\},
\\[1mm]
n^2:\quad
&\rho\in
\bigl\{
(3,3,2,2),\,(4,2,2,2) \bigr\},
\\[1mm]
n^1:\quad
&\rho\in
\bigl\{
(3,2,2,2,2) \bigr\},
\\[1mm]
n^0:\quad
&\rho\in
\bigl\{
(2^6) \bigr\},
\end{align*}

\noindent
\textbf{$B(\rho)=4$:}
\begin{align*}
n^6:\quad
&\rho\in
\bigl\{
(5)
\bigr\},
\\[1mm]
n^5:\quad
&\rho\in
\bigl\{
(3,3),\,(4,2)\bigr\},
\\[1mm]
n^4:\quad
&\rho\in
\bigl\{
(3,2,2)\bigr\},
\\[1mm]
n^3:\quad
&\rho\in
\bigl\{
(2,2,2,2) \bigr\},
\\[1mm]
n^2:\quad
& \hbox{no new cycle types}
\\[1mm]
n^1:\quad
& \hbox{no new cycle types}
\\[1mm]
n^0:\quad
& \hbox{no new cycle types}
\end{align*}

\noindent
\textbf{$B(\rho)=2$:}
\begin{align*}
n^7:\quad
&\rho\in
\bigl\{
(3)
\bigr\},
\\[1mm]
n^6:\quad
&\rho\in
\bigl\{
(2,2)\},
\\[1mm]
n^5:\quad
&\hbox{no new cycle types }
\\[1mm]
n^4:\quad
& \hbox{no new cycle types}
\\[1mm]
n^3:\quad
& \hbox{no new cycle types}
\\[1mm]
n^2:\quad
& \hbox{no new cycle types}
\\[1mm]
n^1:\quad
& \hbox{no new cycle types}
\\[1mm]
n^0:\quad
& \hbox{no new cycle types}
\end{align*}

\noindent
\textbf{$B(\rho)=0$:}
\begin{align*}
n^9:\quad
&\rho=\emptyset.
\end{align*}

\subsection{$C_{(p)}\cdot C_{\tau}$ examples}\label{CpCtauexamples}

In each branching-number sector, we list every contributing cycle type $\rho$ only once, under the highest power of $n$ appearing in its corresponding structure constant.

\subsubsection{$C_{(7)} \cdot C_{(7,2,2)}$}

\begin{table}[htp]
\caption{Example $C_{(7)} \cdot C_{(7,2,2)}$}
\begin{center}
\begin{tabular}{|c|c|c|c|c|c|c|c|}
\hline
$B(\rho)$ & 14 & 12 & 10 & 8 & 6 & 4 & 2 \\
\hline
Max $n$ & 0 & 1 & 2 & 3 & 4 & 5 & 7\\
\hline
Max $\ell(\rho)$ & 4 & 3 & 3 & 3 & 3 & 3 & 2\\
\hline
Next Max $n$ &  & 0 & 1 & 2 & 3 & 4 & \\
\hline
Next Max $\ell(\rho)$ &  & 4 & 4 & 4 & 4 & 4 & \\
\hline
\end{tabular}
\end{center}
\label{default}
\end{table}%

\begin{table}[htp]
\centering
\renewcommand{\arraystretch}{1.2}
\setlength{\tabcolsep}{8pt}
\begin{tabular}{|c|c|}
\hline
\textbf{Power of $n$} & \textbf{$B(\rho)$ appearing} \\
\hline
$0$ & $8,\;10,\;12,\;14$ \\
\hline
$1$ & $6,\;8,\;10,\;12$ \\
\hline
$2$ & $6,\;8,\;10$ \\
\hline
$3$ & $6,\;8$ \\
\hline
$4$ & $4,\;6$ \\
\hline
$5$ & $4$ \\
\hline
$7$ & $2$ \\
\hline
\end{tabular}
\caption{Powers of $n$ and the corresponding branching-number sectors
appearing in $C_{(7)}C_{(7,2,2)}$.}
\label{tab:C7C722}
\end{table}

\begin{align*}
C_{(7)}C_{(7,2,2)}:
\end{align*}

\noindent
\textbf{$B(\rho)=14$:}
\begin{align*}
n^0:\quad
&\rho\in
\bigl\{
(7,7,2,2),\,
(8,7,2),\,
(9,7),\,
(13,2,2),\,
(14,2),\,
(15)
\bigr\}.
\end{align*}

\noindent
\textbf{$B(\rho)=12$:}
\begin{align*}
n^1:\quad
&\rho\in
\bigl\{
(7,6,2),\,
(7,7),\,
(11,2,2),\,
(12,2),\,
(13)
\bigr\},
\\[1mm]
n^0:\quad
&\rho\in
\bigl\{
(6,6,2,2),\,
(7,4,3,2),\,
(7,4,4),\,
(7,5,2,2),\\
&\hspace{1.7cm}
(7,5,3),\,
(8,4,2,2),\,
(8,5,2),\,
(8,6),\\
&\hspace{1.7cm}
(9,3,2,2),\,
(9,4,2),\,
(9,5),\,
(10,2,2,2),\\
&\hspace{1.7cm}
(10,3,2),\,
(10,4),\,
(11,3)
\bigr\}.
\end{align*}

\noindent
\textbf{$B(\rho)=10$:}
\begin{align*}
n^2:\quad
&\rho\in
\bigl\{
(7,5),\,
(9,2,2),\,
(10,2),\,
(11)
\bigr\},
\\[1mm]
n^1:\quad
&\rho\in
\bigl\{
(5,5,2,2),\,
(6,4,2,2),\,
(6,5,2),\,
(6,6),\\
&\hspace{1.7cm}
(7,3,2,2),\,
(7,3,3),\,
(7,4,2),\\
&\hspace{1.7cm}
(8,2,2,2),\,
(8,3,2),\,
(8,4),\,
(9,3)
\bigr\},
\\[1mm]
n^0:\quad
&\rho\in
\bigl\{
(4,4,3,2,2),\,
(4,4,4,2),\,
(5,3,3,2,2),\\
&\hspace{1.7cm}
(5,4,2,2,2),\,
(5,4,3,2),\,
(5,4,4),\,
(5,5,3),\\
&\hspace{1.7cm}
(6,3,2,2,2),\,
(6,3,3,2),\,
(6,4,3),\,
(7,2,2,2,2)
\bigr\}.
\end{align*}

\noindent
\textbf{$B(\rho)=8$:}
\begin{align*}
n^3:\quad
&\rho\in
\bigl\{
(7,2,2),\,
(8,2),\,
(9)
\bigr\},
\\[1mm]
n^2:\quad
&\rho\in
\bigl\{
(4,4,2,2),\,
(5,3,2,2),\,
(5,4,2),\,
(5,5),\\
&\hspace{1.7cm}
(6,2,2,2),\,
(6,3,2),\,
(6,4),\,
(7,3)
\bigr\},
\\[1mm]
n^1:\quad
&\rho\in
\bigl\{
(3,3,3,2,2),\,
(4,3,2,2,2),\,
(4,3,3,2),\\
&\hspace{1.7cm}
(4,4,3),\,
(5,2,2,2,2),\,
(5,3,3)
\bigr\},
\\[1mm]
n^0:\quad
&\rho\in
\bigl\{
(3,3,2,2,2,2),\,
(3,3,3,3),\,
(4,2,2,2,2,2)
\bigr\}.
\end{align*}

\noindent
\textbf{$B(\rho)=6$:}
\begin{align*}
n^4:\quad
&\rho\in
\bigl\{
(5,2,2),\,
(6,2),\,
(7)
\bigr\},
\\[1mm]
n^3:\quad
&\rho\in
\bigl\{
(3,3,2,2),\,
(4,2,2,2),\,
(4,3,2),\,
(4,4),\,
(5,3)
\bigr\},
\\[1mm]
n^2:\quad
&\rho\in
\bigl\{
(3,2,2,2,2),\,
(3,3,3)
\bigr\},
\\[1mm]
n^1:\quad
&\rho\in
\bigl\{
(2,2,2,2,2,2)
\bigr\}.
\end{align*}

\noindent
\textbf{$B(\rho)=4$:}
\begin{align*}
n^5:\quad
&\rho\in
\bigl\{
(3,2,2),\,
(4,2)
\bigr\},
\\[1mm]
n^4:\quad
&\rho\in
\bigl\{
(2,2,2,2)
\bigr\}.
\end{align*}

\noindent
\textbf{$B(\rho)=2$:}
\begin{align*}
n^7:\quad
&\rho\in
\bigl\{
(2,2)
\bigr\}.
\end{align*}

\subsubsection{$C_{(7)} \cdot C_{(6,3,2)}$}\label{exampleC7C632}

Here
\bea
	p < |\tau|, \qquad \tau_i < p \; \forall i, \qquad L = 2.
\eea

\begin{table}[htp]
\caption{Example $C_{(7)} \cdot C_{(6,3,2)}$. Here, $p < |\tau|$, and all parts $\tau_i < p$. Here $L = 2$. Thus, $B(\rho)_{min} = 4$.}
\begin{center}
\begin{tabular}{|c|c|c|c|c|c|c|}
\hline
$B(\rho)$ & 14 & 12 & 10 & 8 & 6 & 4 \\
\hline
Max $n$ & 0 & 1 & 2 & 3 & 4 & 5 \\
\hline
Max $\ell(\rho)$ for max $n$ & 4 & 3 & 3 & 3 & 3 & 3 \\
\hline
Next Max $n$ &  & 0 & 1 & 2 & 3 & 3 \\
\hline
Next Max $\ell(\rho)$ &  & 4 & 4 & 4 & 4 & 4 \\
\hline
\end{tabular}
\end{center}
\label{default}
\end{table}%

\begin{table}[htp]
\centering
\renewcommand{\arraystretch}{1.2}
\setlength{\tabcolsep}{8pt}
\begin{tabular}{|c|c|}
\hline
\textbf{Power of $n$} & \textbf{$B(\rho)$ appearing} \\
\hline
$0$ & $6,\;8,\;10,\;12,\;14$ \\
\hline
$1$ & $8,\;10,\;12$ \\
\hline
$2$ & $6,\;8,\;10$ \\
\hline
$3$ & $4,\;6,\;8$ \\
\hline
$4$ & $6$ \\
\hline
$5$ & $4$ \\
\hline
\end{tabular}
\caption{Powers of $n$ and the corresponding branching-number sectors
appearing in $C_{(7)}C_{(6,3,2)}$.}
\label{tab:C7C632}
\end{table}

\begin{align*}
C_{(7)}C_{(6,3,2)}:
\end{align*}

\noindent
\textbf{$B(\rho)=14$:}
\begin{align*}
n^0:\quad
&\rho\in
\bigl\{
(7,6,3,2),\,
(8,6,3),\,
(9,6,2),\,
(10,6),\\
&\hspace{1.7cm}
(12,3,2),\,
(13,3),\,
(14,2),\,
(15)
\bigr\}.
\end{align*}

\noindent
\textbf{$B(\rho)=12$:}
\begin{align*}
n^1:\quad
&\rho\in
\bigl\{
(6,6,3),\,
(7,6,2),\,
(8,6),\,
(10,3,2),\,
(11,3),\,
(12,2),\,
(13)
\bigr\},
\\[1mm]
n^0:\quad
&\rho\in
\bigl\{
(6,4,3,3),\,
(6,4,4,2),\,
(6,5,3,2),\,
(6,5,4),\,
(6,6,2,2),\\
&\hspace{1.7cm}
(7,4,3,2),\,
(7,5,3),\,
(7,7),\,
(8,3,3,2),\,
(8,4,3),\,
(8,5,2),\\
&\hspace{1.7cm}
(9,3,2,2),\,
(9,3,3),\,
(9,4,2),\,
(9,5),\,
(10,4),\,
(11,2,2)
\bigr\}.
\end{align*}

\noindent
\textbf{$B(\rho)=10$:}
\begin{align*}
n^2:\quad
&\rho\in
\bigl\{
(6,5,2),\,
(6,6),\,
(8,3,2),\,
(9,3),\,
(10,2),\,
(11)
\bigr\},
\\[1mm]
n^1:\quad
&\rho\in
\bigl\{
(5,4,3,2),\,
(5,5,3),\,
(6,3,3,2),\,
(6,4,2,2),\,
(6,4,3),\\
&\hspace{1.7cm}
(7,3,2,2),\,
(7,3,3),\,
(7,4,2),\,
(7,5),\,
(8,4),\,
(9,2,2)
\bigr\},
\\[1mm]
n^0:\quad
&\rho\in
\bigl\{
(4,3,3,3,2),\,
(4,4,3,2,2),\,
(4,4,3,3),\,
(4,4,4,2),\\
&\hspace{1.7cm}
(5,3,3,2,2),\,
(5,3,3,3),\,
(5,4,4),\,
(5,5,2,2),\\
&\hspace{1.7cm}
(6,3,2,2,2),\,
(8,2,2,2)
\bigr\}.
\end{align*}

\noindent
\textbf{$B(\rho)=8$:}
\begin{align*}
n^3:\quad
&\rho\in
\bigl\{
(6,3,2),\,
(6,4),\,
(7,3),\,
(8,2),\,
(9)
\bigr\},
\\[1mm]
n^2:\quad
&\rho\in
\bigl\{
(4,3,3,2),\,
(4,4,3),\,
(5,3,2,2),\,
(5,3,3),\,
(5,4,2),\,
(5,5),\,
(7,2,2)
\bigr\},
\\[1mm]
n^1:\quad
&\rho\in
\bigl\{
(3,3,3,2,2),\,
(3,3,3,3),\,
(4,3,2,2,2),\,
(4,4,2,2),\,
(6,2,2,2)
\bigr\},
\\[1mm]
n^0:\quad
&\rho\in
\bigl\{
(3,3,2,2,2,2),\,
(5,2,2,2,2)
\bigr\}.
\end{align*}

\noindent
\textbf{$B(\rho)=6$:}
\begin{align*}
n^4:\quad
&\rho\in
\bigl\{
(4,3,2),\,
(5,3),\,
(6,2),\,
(7)
\bigr\},
\\[1mm]
n^3:\quad
&\rho\in
\bigl\{
(3,3,2,2),\,
(3,3,3),\,
(4,4),\,
(5,2,2)
\bigr\},
\\[1mm]
n^2:\quad
&\rho\in
\bigl\{
(3,2,2,2,2),\,
(4,2,2,2)
\bigr\},
\\[1mm]
n^0:\quad
&\rho\in
\bigl\{
(2,2,2,2,2,2)
\bigr\}.
\end{align*}

\noindent
\textbf{$B(\rho)=4$:}
\begin{align*}
n^5:\quad
&\rho\in
\bigl\{
(3,2,2),\,
(3,3),\,
(4,2)
\bigr\},
\\[1mm]
n^3:\quad
&\rho\in
\bigl\{
(2,2,2,2)
\bigr\}.
\end{align*}


\subsubsection{$C_{(7)} \cdot C_{(8,2)}$}

Here
\bea
	p < |\tau|, \qquad \tau_1 > p.
\eea

\begin{table}[htp]
\caption{Example $C_{(7)} \cdot C_{(8,2)}$. Here, $p < |\tau|$, no parts $\tau_i = p$, and one part $\tau_1 > 7$. Thus, $B(\rho)_{min} = 2$, and $n_{max} = 6$.}
\begin{center}
\begin{tabular}{|c|c|c|c|c|c|c|c|}
\hline
$B(\rho)$ & 14 & 12 & 10 & 8 & 6 & 4 &2 \\
\hline
Max $n$ & 0 & 1 & 2 & 3 & 4 & 5 & 6 \\
\hline
Max $\ell(\rho)$ for max $n$ & 3 & 2 & 2 & 2 & 2 & 2 & 2 \\
\hline
Next Max $n$ &  & 0 & 1 & 2 & 3 & 4 &  \\
\hline
Next Max $\ell(\rho)$ &  & 3 & 3 & 3 & 3 & 3 &  \\
\hline
\end{tabular}
\end{center}
\label{default}
\end{table}%

\begin{table}[htp]
\centering
\renewcommand{\arraystretch}{1.2}
\setlength{\tabcolsep}{8pt}
\begin{tabular}{|c|c|}
\hline
\textbf{Power of $n$} & \textbf{$B(\rho)$ appearing} \\
\hline
$0$ & $6,\;8,\;10,\;12,\;14$ \\
\hline
$1$ & $6,\;8,\;10,\;12$ \\
\hline
$2$ & $6,\;8,\;10$ \\
\hline
$3$ & $4,\;6,\;8$ \\
\hline
$4$ & $4,\;6$ \\
\hline
$5$ & $4$ \\
\hline
$6$ & $2$ \\
\hline
\end{tabular}
\caption{Powers of $n$ and the corresponding branching-number sectors 
appearing in $C_{(7)}C_{(8,2)}$.}
\label{tab:C7C82}
\end{table}

\begin{align*}
C_{(7)}C_{(8,2)}:
\end{align*}

\noindent
\textbf{$B(\rho)=14$:}
\begin{align*}
n^0:\quad
&\rho\in
\bigl\{
(8,7,2),\,
(8,8),\,
(14,2),\,
(15)
\bigr\}.
\end{align*}

\noindent
\textbf{$B(\rho)=12$:}
\begin{align*}
n^1:\quad
&\rho\in
\bigl\{
(8,6),\,
(12,2),\,
(13)
\bigr\},
\\[1mm]
n^0:\quad
&\rho\in
\bigl\{
(7,6,2),\,
(7,7),\,
(8,4,3),\,
(8,5,2),\,
(9,4,2),\,
(9,5),\\
&\hspace{1.7cm}
(10,3,2),\,
(10,4),\,
(11,2,2),\,
(11,3)
\bigr\}.
\end{align*}

\noindent
\textbf{$B(\rho)=10$:}
\begin{align*}
n^2:\quad
&\rho\in
\bigl\{
(10,2),\,
(11)
\bigr\},
\\[1mm]
n^1:\quad
&\rho\in
\bigl\{
(6,5,2),\,
(6,6),\,
(7,4,2),\,
(7,5),\,
(8,3,2),\,
(8,4),\,
(9,2,2),\,
(9,3)
\bigr\},
\\[1mm]
n^0:\quad
&\rho\in
\bigl\{
(4,4,4,2),\,
(5,4,3,2),\,
(5,4,4),\,
(5,5,2,2),\,
(5,5,3),\\
&\hspace{1.7cm}
(6,3,3,2),\,
(6,4,2,2),\,
(6,4,3),\,
(7,3,2,2),\,
(7,3,3),\,
(8,2,2,2)
\bigr\}.
\end{align*}

\noindent
\textbf{$B(\rho)=8$:}
\begin{align*}
n^3:\quad
&\rho\in
\bigl\{
(8,2),\,
(9)
\bigr\},
\\[1mm]
n^2:\quad
&\rho\in
\bigl\{
(5,4,2),\,
(5,5),\,
(6,3,2),\,
(6,4),\,
(7,2,2),\,
(7,3)
\bigr\},
\\[1mm]
n^1:\quad
&\rho\in
\bigl\{
(4,3,3,2),\,
(4,4,2,2),\,
(4,4,3),\,
(5,3,2,2),\,
(5,3,3),\,
(6,2,2,2)
\bigr\},
\\[1mm]
n^0:\quad
&\rho\in
\bigl\{
(3,3,3,2,2),\,
(3,3,3,3),\,
(4,3,2,2,2),\,
(5,2,2,2,2)
\bigr\}.
\end{align*}

\noindent
\textbf{$B(\rho)=6$:}
\begin{align*}
n^4:\quad
&\rho\in
\bigl\{
(6,2),\,
(7)
\bigr\},
\\[1mm]
n^3:\quad
&\rho\in
\bigl\{
(4,3,2),\,
(4,4),\,
(5,2,2),\,
(5,3)
\bigr\},
\\[1mm]
n^2:\quad
&\rho\in
\bigl\{
(3,3,2,2),\,
(3,3,3),\,
(4,2,2,2)
\bigr\},
\\[1mm]
n^1:\quad
&\rho\in
\bigl\{
(3,2,2,2,2)
\bigr\},
\\[1mm]
n^0:\quad
&\rho\in
\bigl\{
(2,2,2,2,2,2)
\bigr\}.
\end{align*}

\noindent
\textbf{$B(\rho)=4$:}
\begin{align*}
n^5:\quad
&\rho\in
\bigl\{
(4,2),\,
(5)
\bigr\},
\\[1mm]
n^4:\quad
&\rho\in
\bigl\{
(3,2,2),\,
(3,3)
\bigr\},
\\[1mm]
n^3:\quad
&\rho\in
\bigl\{
(2,2,2,2)
\bigr\}.
\end{align*}

\noindent
\textbf{$B(\rho)=2$:}
\begin{align*}
n^6:\quad
&\rho\in
\bigl\{
(2,2)
\bigr\}.
\end{align*}


\subsubsection{$C_{(7)}\cdot C_{(5,3)}:$}\label{exampleC7C53}

Here, 
\bea
	&&p < |\tau|, \qquad B(\tau) = p-1, \qquad \tau_i < p, \qquad \forall i,\\
	&& L = 2.
\eea

\begin{table}[htp]
\centering
\renewcommand{\arraystretch}{1.2}
\setlength{\tabcolsep}{8pt}
\begin{tabular}{|c|c|}
\hline
\textbf{Power of $n$} & \textbf{$B(\rho)$ appearing} \\
\hline
$0$ & $6,\;8,\;10,\;12$ \\
\hline
$1$ & $4,\;6,\;8,\;10$ \\
\hline
$2$ & $6,\;8$ \\
\hline
$3$ & $4,\;6$ \\
\hline
$4$ & $2,\;4$ \\
\hline
$5$ & $2$ \\
\hline
\end{tabular}
\caption{Powers of $n$ and the corresponding branching-number sectors
appearing in $C_{(7)}C_{(5,3)}$.}
\label{tab:C7C53-powers}
\end{table}

\begin{align*}
C_{(7)}C_{(5,3)}:
\end{align*}

\noindent
\textbf{$B(\rho)=12$:}
\begin{align*}
n^0:\quad
&\rho\in
\bigl\{
(7,5,3),\,
(9,5),\,
(11,3),\,
(13)
\bigr\}.
\end{align*}

\noindent
\textbf{$B(\rho)=10$:}
\begin{align*}
n^1:\quad
&\rho\in
\bigl\{
(7,5),\,
(9,3),\,
(11)
\bigr\},
\\[1mm]
n^0:\quad
&\rho\in
\bigl\{
(5,4,4),\,
(5,5,3),\,
(6,4,3),\,
(6,5,2),\,
(6,6),\\
&\hspace{1.7cm}
(7,3,3),\,
(8,3,2),\,
(8,4),\,
(10,2)
\bigr\}.
\end{align*}

\noindent
\textbf{$B(\rho)=8$:}
\begin{align*}
n^2:\quad
&\rho\in
\bigl\{
(5,5),\,
(7,3),\,
(9)
\bigr\},
\\[1mm]
n^1:\quad
&\rho\in
\bigl\{
(4,4,3),\,
(5,3,3),\,
(5,4,2),\,
(6,3,2),\,
(6,4),\,
(8,2)
\bigr\},
\\[1mm]
n^0:\quad
&\rho\in
\bigl\{
(3,3,3,3),\,
(4,3,3,2),\,
(5,3,2,2),\,
(7,2,2)
\bigr\}.
\end{align*}

\noindent
\textbf{$B(\rho)=6$:}
\begin{align*}
n^3:\quad
&\rho\in
\bigl\{
(5,3),\,
(7)
\bigr\},
\\[1mm]
n^2:\quad
&\rho\in
\bigl\{
(3,3,3),\,
(4,3,2),\,
(4,4),\,
(6,2)
\bigr\},
\\[1mm]
n^1:\quad
&\rho\in
\bigl\{
(3,3,2,2),\,
(5,2,2)
\bigr\},
\\[1mm]
n^0:\quad
&\rho\in
\bigl\{
(3,2,2,2,2),\,
(4,2,2,2)
\bigr\}.
\end{align*}

\noindent
\textbf{$B(\rho)=4$:}
\begin{align*}
n^4:\quad
&\rho\in
\bigl\{
(3,3),\,
(5)
\bigr\},
\\[1mm]
n^3:\quad
&\rho\in
\bigl\{
(3,2,2),\,
(4,2)
\bigr\},
\\[1mm]
n^1:\quad
&\rho\in
\bigl\{
(2,2,2,2)
\bigr\}.
\end{align*}

\noindent
\textbf{$B(\rho)=2$:}
\begin{align*}
n^5:\quad
&\rho\in
\bigl\{
(3)
\bigr\},
\\[1mm]
n^4:\quad
&\rho\in
\bigl\{
(2,2)
\bigr\}.
\end{align*}

\subsubsection{$C_{(7)}C_{(3,2,2)}:$}

Here
\bea
	p = |\tau|, \qquad \tau_i < p, \qquad \forall i.
\eea

\begin{table}[htp]
\centering
\renewcommand{\arraystretch}{1.2}
\setlength{\tabcolsep}{8pt}
\begin{tabular}{|c|c|}
\hline
\textbf{Power of $n$} & \textbf{$B(\rho)$ appearing} \\
\hline
$0$ & $6,\;8,\;10$ \\
\hline
$1$ & $4,\;6,\;8$ \\
\hline
$2$ & $4,\;6$ \\
\hline
$3$ & $2,\;4$ \\
\hline
$4$ & $2$ \\
\hline
\end{tabular}
\caption{Powers of $n$ and the corresponding branching-number sectors
appearing in $C_{(7)}C_{(3,2,2)}$.}
\label{tab:C7C322-powers}
\end{table}

\begin{align*}
C_{(7)}C_{(3,2,2)}:
\end{align*}

\noindent
\textbf{$B(\rho)=10$:}
\begin{align*}
n^0:\quad
&\rho\in
\bigl\{
(7,3,2,2),\,
(8,3,2),\,
(9,2,2),\,
(9,3),\,
(10,2),\,
(11)
\bigr\}.
\end{align*}

\noindent
\textbf{$B(\rho)=8$:}
\begin{align*}
n^1:\quad
&\rho\in
\bigl\{
(6,3,2),\,
(7,2,2),\,
(7,3),\,
(8,2),\,
(9)
\bigr\},
\\[1mm]
n^0:\quad
&\rho\in
\bigl\{
(4,3,3,2),\,
(4,4,2,2),\,
(4,4,3),\,
(5,3,2,2),\\
&\hspace{1.7cm}
(5,3,3),\,
(5,4,2),\,
(5,5),\,
(6,2,2,2),\,
(6,4)
\bigr\}.
\end{align*}

\noindent
\textbf{$B(\rho)=6$:}
\begin{align*}
n^2:\quad
&\rho\in
\bigl\{
(5,2,2),\,
(5,3),\,
(6,2),\,
(7)
\bigr\},
\\[1mm]
n^1:\quad
&\rho\in
\bigl\{
(3,3,2,2),\,
(3,3,3),\,
(4,2,2,2),\,
(4,3,2),\,
(4,4)
\bigr\},
\\[1mm]
n^0:\quad
&\rho\in
\bigl\{
(3,2,2,2,2)
\bigr\}.
\end{align*}

\noindent
\textbf{$B(\rho)=4$:}
\begin{align*}
n^3:\quad
&\rho\in
\bigl\{
(4,2),\,
(5)
\bigr\},
\\[1mm]
n^2:\quad
&\rho\in
\bigl\{
(3,2,2),\,
(3,3)
\bigr\},
\\[1mm]
n^1:\quad
&\rho\in
\bigl\{
(2,2,2,2)
\bigr\}.
\end{align*}

\noindent
\textbf{$B(\rho)=2$:}
\begin{align*}
n^4:\quad
&\rho\in
\bigl\{
(3)
\bigr\},
\\[1mm]
n^3:\quad
&\rho\in
\bigl\{
(2,2)
\bigr\}.
\end{align*}

\end{document}